\documentclass{aa}  
\usepackage[varg]{txfonts}
\usepackage{graphicx}
\usepackage{siunitx}
\usepackage{xcolor}
\usepackage{natbib}
\usepackage{boldline}
\usepackage{nccmath}
\usepackage{amsmath}
\usepackage{tabularx}
\usepackage{algorithm2e}
\usepackage{csquotes}
\usepackage{comment}
\usepackage{longtable}
\usepackage{gensymb}
\usepackage{enumitem}
\usepackage{float}
\usepackage{subcaption}
\usepackage[colorlinks,citecolor=blue,urlcolor=blue,bookmarks=false,allcolors=blue,hypertexnames=true]{hyperref} 

\makeatletter
\DeclareRobustCommand{\OI}{%
  \mbox[{O\check@mathfonts\fontsize\sf@size\z@\selectfont I}]%
}
\DeclareRobustCommand{\OII}{%
  \mbox[{O\check@mathfonts\fontsize\sf@size\z@\selectfont II}]~%
}
\DeclareRobustCommand{\OIII}{%
  \mbox[{O\check@mathfonts\fontsize\sf@size\z@\selectfont III}]~%
}
\DeclareRobustCommand{\NII}{%
  \mbox[{N\check@mathfonts\fontsize\sf@size\z@\selectfont II}]%
}
\DeclareRobustCommand{\SII}{%
  \mbox[{S\check@mathfonts\fontsize\sf@size\z@\selectfont II}]%
}
\makeatother

\def \cmcube      {\,$\mathrm{cm}^{-3}$}

\def \microgauss     {\,$\mu\mathrm{G}$}
\def \kms         {\,km$\,$s$^\mathrm{-1}$\xspace}

\def \deg         {\text{$^\mathrm{\circ}$}}

\def \arcsec      {\text{$^\mathrm{\prime\prime}$}\xspace}

\def \mujybeam    {\,$\mathrm{\mu}$Jy\,beam$^\mathrm{-1}$}

\def \whz         {\,W\,Hz$^{-1}$\xspace}
\def \simi        {$\sim$}

\def \ergsunit    {\,$\mathrm{erg\,s^{-1} cm^{-2} \AA^{-1}}$}
\def \ergpers     {\,$\mathrm{erg\,s^{-1}}$}

\newcommand{\hbeta}{\text{H\textsc{$\beta$}}}
\newcommand{\halpha}{\text{H\textsc{$\alpha$}}}
\newcommand{\lyalpha}{\text{Ly\textsc{$\alpha$}}}
\newcommand{\hgamma}{\text{H\textsc{$\gamma$}}}
\newcommand{\hdelta}{\text{H\textsc{$\delta$}}}
\newcommand{\hepsilon}{\text{H\textsc{$\epsilon$}}}

\newcommand{\Nii}{[N\textsc{ii}]\,$\lambda\lambda$6548,6583}
\newcommand{\Sii}{[S\textsc{ii}]\,$\lambda\lambda$6716,6731}
\newcommand{\Niii}{[Ne\,\textsc{iii}]\,$\lambda$3869}
\newcommand{\Hei}{He\textsc{i}\,$\lambda$3889}
\newcommand{\Heii}{He\textsc{i}\,$\lambda$5876}
\newcommand{\Oi}{[O\textsc{i}]\,$\lambda$6300}
\newcommand{\Oii}{[O\textsc{ii}]\,$\lambda\lambda$3726,3729}
\newcommand{\Oiii}{[O\textsc{iii}]\,$\lambda\lambda$4959,5007}

\newcommand{\oiiihbeta}{\text{[O\textsc{iii}]}/\text{H\textsc{$\beta$}}}
\newcommand{\niihalpha}{\text{[N\textsc{ii}]}/\text{H\textsc{$\alpha$}}}
\newcommand{\oihalpha}{\text{[O\textsc{i}]}/\text{H\textsc{$\alpha$}}}
\newcommand{\siihalpha}{\text{[S\textsc{ii}]}/\text{H\textsc{$\alpha$}}}
\newcommand{\siiratio}{\text{[S\textsc{ii}]6716}/\text{[S\textsc{ii}]6731}}
\newcommand{\oiiioii}{\text{[O\textsc{iii}]}/\text{[O\textsc{ii}]}}

\newcommand{\Msun}{\,\text{$\rm M_\odot$}}

\begin{document} 
\title{Extended shocks and jet--gas interaction in a $z\approx3.5$ radio AGN revealed by JWST/NIRSpec IFU}

\author{Pranav Kukreti\inst{1}\thanks{\email{kukreti@uni-heidelberg.de}}, Bruno Dall'Agnol de Oliveira\inst{1}, Dominika Wylezalek\inst{1}, Wuji Wang\inst{2}, Andrey Vayner\inst{3}, Carlos De Breuck\inst{4}, David S. N. Rupke\inst{5,1}, Nicole P. H. Nesvadba\inst{6}, and Joël Vernet\inst{4}}

\authorrunning{Kukreti et al.}
\titlerunning{Shocks, photoionisation and jet--gas interaction in an HzRG at $z\approx3.5$}

\institute{Astronomisches Rechen-Institut, Zentrum für Astronomie der Universität Heidelberg, Mönchhofstr. 12-14, 69120 Heidelberg,\\Germany\and
Caltech/IPAC, 1200 E. California Blvd. Pasadena, CA 91125, USA\and
Florida Gulf Coast University, 10501 FGCU Blvd. South, Fort Myers, 33965, FL, USA\and
European Southern Observatory, Karl-Schwarzschild-Straße 2, 85748 Garching, Germany\and
Department of Physics, Rhodes College, 2000 N. Parkway, Memphis, TN, 38104, USA\and
Université de la Côte d’Azur, Observatoire de la Côte d’Azur, CNRS, Laboratoire Lagrange, Boulevard de l’Observatoire, CS 34229, Nice cedex 4 F-06304, France}
\abstract{Feedback from active galactic nuclei (AGN) is understood to play a key role in galaxy evolution. High-redshift radio galaxies (HzRGs) are ideal laboratories for studying AGN feedback, as they host both luminous quasars and powerful radio jets. We investigate the ionisation mechanisms and jet--gas interaction in the HzRG 4C+03.24 ($z \approx 3.5$) using JWST/NIRSpec IFU observations. We detect spatially extended ionised gas with enhanced low-ionisation emission-line ratios (\oihalpha, \niihalpha, \siihalpha) and elevated velocity dispersions ($\gtrsim$\,350\,\kms), consistent with fast radiative shocks. This shock-like emission extends to $\sim$10 kpc from the quasar, suggesting that mechanical feedback is acting on almost circumgalactic scales. In several spaxels, the observed line ratios are also consistent with precursor gas in shocked regions. The measured electron densities and Balmer-line luminosities agree with shock-model predictions, supporting an origin in post-shock radiatively cooling gas. We further investigate a jet--gas interaction region located $\sim$15 kpc from the quasar and identify a $\sim$2\,kpc overdense structure (electron density $\approx 4.3 \times 10^3\,{\rm cm^{-3}}$) that likely causes the observed jet deflection. Enhanced low-ionisation line ratios immediately downstream of the interaction region suggest that the jet drives shocks into the surrounding medium, while the dense clouds responsible for the deflection are not completely disrupted. We estimate that shock-ionised gas accounts for $\approx$\,30\% of the ionised gas mass and kinetic energy in the system, showing that shocks can contribute substantially to the ionised gas budget of obscured quasars. 4C+03.24 therefore provides a rare opportunity to simultaneously study feedback acting through different channels in the high-redshift Universe.}
\keywords{Galaxies: active -- Galaxies: high-redshift -- Galaxies: jets -- quasars: emission lines -- Radio continuum: galaxies -- Galaxies: individual: 4C+03.24}
    \date{Received 13 May 2026 / Accepted 02 December 2026}    

    \maketitle
\section{Introduction}
\label{introduction}

Feedback driven by active galactic nuclei (AGN) is critical for models of galaxy evolution that aim to reproduce the observed present-day galaxy population. This is especially important for massive galaxies, where the negative feedback from AGN can lead to the cessation of star formation \citep{Silk1998,DiMatteo2005,Fabian2012}. Without this negative feedback, the simulated galaxies become too large and too massive \citep{Dubois2016TheFeedback}. The radiative and mechanical energy required for AGN feedback can be carried by different physical mechanisms -- accretion-driven winds, radiation pressure and collimated jets of plasma (see \citealt{King2015, Harrison2024ObservationalInterpretation} for reviews).\par

Negative feedback occurs when the large amounts of energy released during an active phase couple with the surrounding gas on galactic and intergalactic scales. On galactic scales, the gas can be kinematically disturbed and accelerated to high velocities, in some cases driving fast outflows (\simi1000\kms). This keeps the gas clouds turbulent and prevents them from collapsing to form stars (e.g. \citealt{Maiolino2012,Cicone2014,Carniani2016,Morganti2017b}), and can also remove them from the host galaxy. Beyond the galaxy, this released energy can heat the intergalactic medium and suppress the accretion of gas that would otherwise condense into molecular clouds to form stars \citep{McNamara2012,Croton2006}. \par
\begin{figure*}
\centering
\includegraphics[width=2\columnwidth]{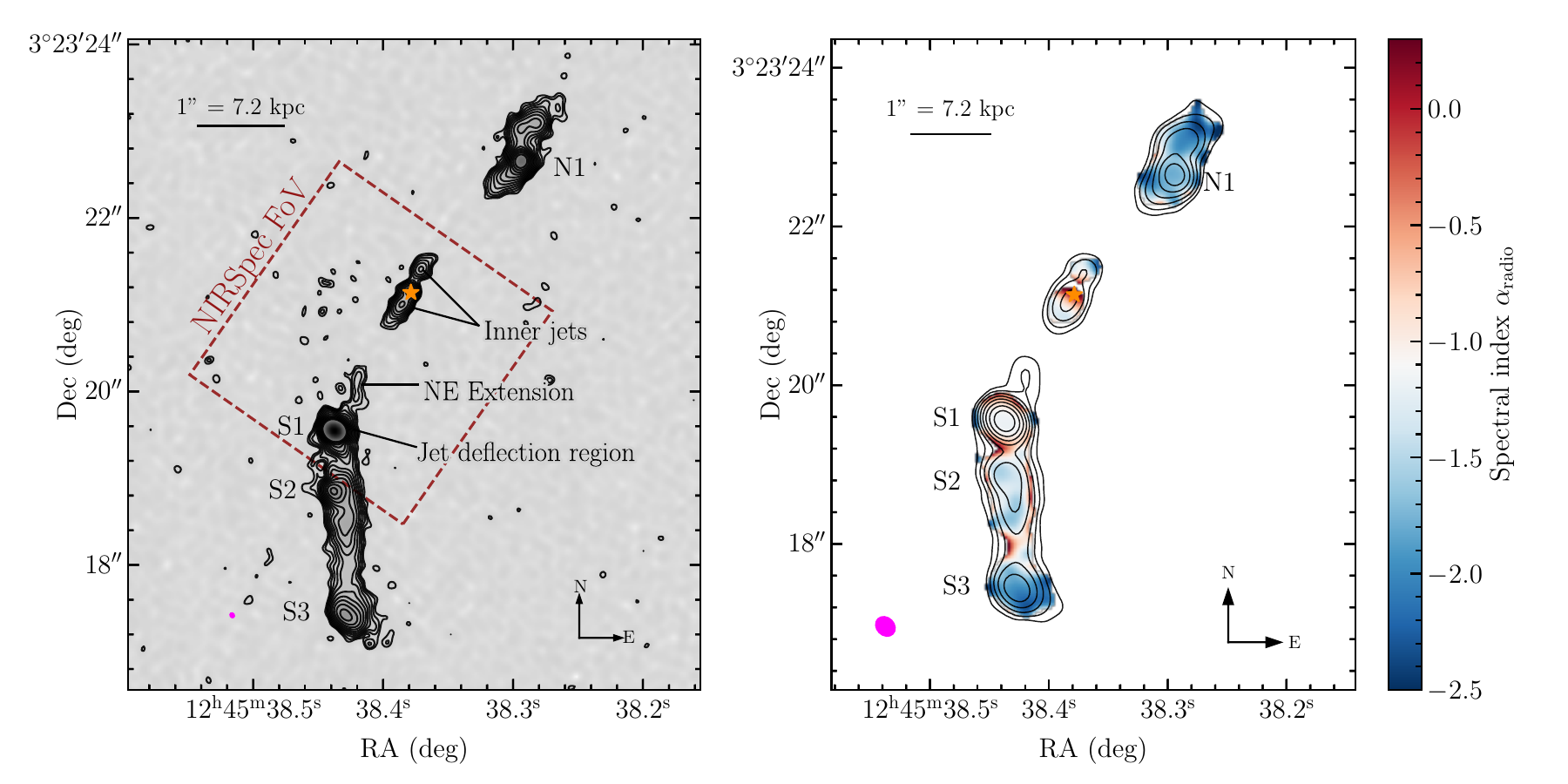}    
\caption{\textit{Left.} Radio continuum map at observed frequency of 15 GHz (Ku band) with the VLA in A configuration, described in Section~\ref{vla data}. Contour levels are at $3\sigma_\mathrm{RMS}\times(\sqrt{2})^{n}$, where $n=0,1,2,\ldots$ and $\sigma_\mathrm{RMS}=4$\,\mujybeam. The synthesised beam of 0.15\arcsec$\times$0.13\arcsec is shown as a magenta ellipse in the bottom-left corner. The hotspots in the south (S1, S2, and S3), the north (N1), and the inner jets are labelled. The jet deflection region and an extension from the S1 hotspot towards the inner jets are also labelled. An orange star marks the location of the quasar here and in the spectral index plot. The NIRSpec IFU FoV is marked by the dark red box. \textit{Right.} Spectral index ($\alpha_\mathrm{radio}$) map from $8.4-15$\,GHz made using the VLA maps, defined as $S\propto \nu^{\alpha_\mathrm{radio}}$. The synthesised beam size for this map is 0.29\arcsec$\times$0.24\arcsec, shown in magenta in the bottom-left corner. Contours are from the 15\,GHz continuum image, smoothed to match the resolution of the 8.4\,GHz image. }
\label{radio map}
\end{figure*}
One of the clearest signatures of the coupling between the energy released by an active galactic nucleus and the surrounding gas is the ionisation state of the gas. In the unified model of AGN, the UV photons released are confined by an optically thick dusty torus at the centre and escape in a biconical structure aligned along the polar axis \citep{Antonucci1993,Netzer2015,Hickox2018ObscuredNuclei}. This radiation field then ionises the gas in the vicinity of the supermassive black hole and on galactic scales. Evidence for such biconical photoionising structures has been found in studies using spatially resolved optical emission-line data for AGN in nearby ($z\lesssim0.5$; e.g. \citealt{Cracco2016,Venturi2021,Durre2018TheStructure,Riffel2021PowerfulA}), and high-redshift galaxies ($z\gtrsim2$; e.g. \citealt{Wang2024JWSTAGN,Vayner2023FirstHost,Motohara2000InfraredGalaxy}). Alternatively, the released energy can drive shocks into the ambient medium and ionise the gas. These shocks can be powered by radiation-pressure-driven winds, collimated jets, and expanding, overpressured bubbles. Many studies have found observational evidence for shocks in AGN host galaxies at all epochs (e.g. \citealt{Vayner2025PowerfulUniverse,Nesvadba2006ExtremeUniverse,Sankar2025JWST0.4,Ali2025Jet-modeObservations}).\par

This negative feedback is expected to be even more widespread at cosmic noon ($z\approx1-3$; \citealt{Madau2014,Aird2015The5}), when both the cosmic star formation rate density and black hole accretion rate density were at their peak. The co-evolution of these two quantities makes this epoch particularly interesting for feedback studies. In this regard, high-redshift radio galaxies (HzRGs; $z\gtrsim2$) are unique, as they exhibit both powerful jets and a quasar. This makes them particularly well-suited for studying both radiative and mechanically driven feedback within the same source at cosmic noon and beyond. These systems host a type--2 quasar, reside in dense environments \citep{Wylezalek2012The3.8,Wylezalek2013GalaxySpitzer,Wang2025Gas-PoorFeedback,Wang2025} and are typically characterised by high radio luminosities (L$_\mathrm{500\,MHz}\gtrsim10^{27}$\whz) and ultra-steep radio spectra with spectral indices $\alpha_\mathrm{radio}<-1.2$ \citep{Miley2008DistantEnvironments,DeBreuck2010TheSurvey}. Multiple efforts have been made over the years to detect and constrain the feedback from HzRGs. Studies of the warm ionised gas ($T\approx10^{4}$\,K) have found fast (\simi1000\kms) outflows extending over several kpc \citep{Nesvadba2006ExtremeUniverse,Nesvadba2008,Nesvadba2017TheEra,Collet2016KinematicSINFONI,Wang2024JWSTAGN}.\par

\textit{4C+03.24} - In this paper, we present the ionisation conditions of the gas in 4C+03.24 -- an HzRG at $z=3.5657$ \citep{Nesvadba2017a}. Its high radio luminosity of L$_\mathrm{500\,MHz}=1.6\times10^{29}$\whz and bolometric luminosity of $L_{\mathrm{bol}}=(4.0\pm1.0)\times10^{47}$\,\ergpers \citep{Falkendal2019MassiveGalaxies} make it one of the most powerful quasars in the Universe. Using SINFONI IFU data, \citet{Nesvadba2017a} studied the ionised gas kinematics traced with the \Oiii~line and found a large range of line widths across different locations, indicating varying levels of turbulence in the ionised gas in this system. They found that the most turbulent gas is concentrated in the central region, with emission-line widths reaching full widths at half-maximum (FWHM) of up to \simi2500\kms. In the large-scale ionised gas south of the quasar, they measured emission-line widths of FWHM\,\simi$700-900$\kms, whereas the northern region exhibits considerably narrower line widths of FWHM\simi300\kms. Extended \lyalpha\ emission spanning a projected spatial extent of \simi250\,kpc has also been detected in this source by \citet{vanOjik1996AHalo.}, with evidence for neutral gas absorption along the line of sight reported by \citet{Wang20233DAGN}. \par

The radio morphology of 4C+03.24, shown in Fig.~\ref{radio map}, is complex and peculiar, spanning a physical size of \simi50\,kpc. The most striking feature, which we discuss in detail in this paper, is the strong deflection in the jet flow to the south. This deflection point has been proposed to be a site of strong jet--gas interaction by \citet{vanOjik1996AHalo.}. The hotspot at this deflection point is also the brightest region and contains the majority of the radio flux density. Further south, two more hotspots are visible, and one hotspot is also seen in the north. The peculiar radio morphology, the jet--gas interaction, and the wide range of ionised gas kinematics observed in this source make it a strong candidate for studying the different ways in which AGN-driven feedback manifests in the high-$z$ Universe. \par

Studying the rest-frame optical spectra of these high-$z$ AGN is challenging with ground-based telescopes, especially when seeking to detect weak emission lines that can help probe ionisation mechanisms. Key optical diagnostic lines (e.g., \OI, \halpha, \NII~and \SII) are also redshifted out to the near-infrared regime, where telluric absorption from the atmosphere is strong. With the advent of the James Webb Space Telescope (JWST; \citealt{Rigby2023TheCommissioning}), it is now possible to detect such lines at high spectral resolution, thereby enabling detailed kinematic analysis. The Near-Infrared Spectrograph (NIRSpec; \citealt{Boker2022TheSpectroscopy}) on board provides wavelength coverage from \simi$1-5$\,$\mu$m, making it possible to detect, in high-$z$ sources, the rest-frame optical emission lines commonly used for low-$z$ AGN feedback studies. The $3\arcsec\times3\arcsec$ field of view (FoV) in IFU mode, with a point spread function (PSF) of \simi0.1$\arcsec$, covers a large region at these redshifts with sufficient angular resolution to resolve regions with varying gas properties. We therefore use NIRSpec IFU data to study the properties of the ionised gas in the HzRG 4C+03.24. \par

This paper is structured as follows: in Section~\ref{observations and data}, we describe the JWST NIRSpec and VLA data used and the data reduction procedure. In Section~\ref{emission line modelling}, we briefly summarise the modelling of the emission-line spectra and the ionised gas kinematics. In Section~\ref{spectral index maps}, we outline the procedure for constructing the radio spectral index map. We present our results on line ratios, comparisons with ionisation models, gas mass and energetics, and jet deflection and radio spectral properties in Section~\ref{results}. We discuss these results in Section~\ref{discussion}, and finally summarise our findings in Section~\ref{Conclusions}. Throughout the paper, we define the radio spectral index $\alpha$ with the convention: $S\propto\nu^{\alpha}$. We denote this spectral index with $\alpha_\mathrm{radio}$ throughout the paper, to avoid any confusion with the power-law index of the AGN continuum in Section~\ref{models}. The cosmology adopted in this work assumes a flat $\Lambda$CDM universe with H$_\mathrm{0}$ = 70 km s$^\mathrm{-1}$ Mpc$^\mathrm{-1}$, $\Omega_\mathrm{M}=0.3,$ and $\Omega_\mathrm{vac}=0.7$.\par

\section{Observations and data reduction}
\label{observations and data}

\subsection{NIRSpec data}
The JWST dataset used in this paper is for one of the four HzRGs presented in \citet{Wang2025} and observed in a Cycle 1 General Observer (GO) program, JWST-GO-1970 (PI: Wang), between UT 02 July 2023 and 03 July 2023. The observations were taken with NIRSpec in IFU mode with the G235H/F170LP grating, which provides spectral coverage from 1.66 to 3.17 $\mu$m, corresponding to a rest-frame wavelengths of 3635.81 to 6943.10~\AA~at the redshift of 4C+03.24, and gives a spectral resolution of 85 to 150\,\kms. The on-target exposure time was 4\,h for 4C+03.24 in addition to a leakage exposure of 0.4\,h. The dataset was processed using the JWST Science Calibration pipeline (version 1.13.4). For more information on the data reduction, we refer the reader to \citet{Wang2025}, where the steps for different pipeline stages, such as $1/f$ noise subtraction, outlier removal, background subtraction, are described in detail. The final data cube used has an RMS noise of $(4.4-5.4)\times10^{-22}$\ergsunit at the observed wavelength of 2.1\,$\mu$m. The PSF of the NIRSpec data used here has an FWHM of \simi$0.11\arcsec$ \citep{Wang2025,Vayner2025PowerfulUniverse}. Since 4C+03.24 is a type-2 AGN, the bright point-like quasar is obscured by the circumnuclear dust, and the continuum from the PSF is very weak relative to the extended emission. We note that we did not detect any significant wiggles in the spectra due to PSF undersampling, and therefore our emission-line modelling in the next section is not affected by them.\par

\subsection{VLA data}
\label{vla data}
To construct the radio continuum maps, we used VLA A-configuration data at X-band (8.4\,GHz) and Ku-band (15\,GHz). At the redshift of 4C+03.24, they trace rest-frame emission at 38.4\,GHz and 68.5\,GHz, respectively. Observations in the Ku-band were taken on 20 December 2024, 02 January and 03 January 2025 (project code 24B-147, PI: De Breuck) with the full bandwidth from 12 to 18 GHz, and were also presented in \citet{Wang2025}. The band was split into 48 spectral windows, each with 64 channels and a channel width of 2 MHz. The on-source time was 5\,h (8.7\,h total) with a sample integration time of 2\,s. Since we want to study the extended structure, which requires a good sampling of the uv plane, the observations were planned to provide a contiguous coverage of the local sidereal time range. 3C\,286 and J1224+0330 were used as the flux and phase calibrators, respectively. Pointing calibration was also performed using both calibrators, with a 256\,MHz bandwidth. The flagging, cross-calibration, bandpass calibration, imaging and self-calibration were performed using the standard procedures in Common Astronomy Software Applications (CASA; \citealt{Bean2022CASAAstronomy}). The flux density scale was set according to \citet{Perley2017AnGHz}. Finally, imaging was done with Briggs weighting and \texttt{robust=0.0}, which gave an angular resolution of $0.15\arcsec\times0.13\arcsec$ (beam position angle = 56.5\deg), and an off-source RMS noise of $\approx$\,4\mujybeam. The continuum image is shown in Fig.~\ref{radio map}.\par

For the X-band image, we used archival data from observations on 22 and 23 August 1991 (Project code AM336) using the old VLA receivers and a 50 MHz bandwidth centred at 8.414\,GHz. The on-source time was 122\,min with a sample integration time of 10\,s. The flux and phase calibrators were 3C\,286 and 1239+075, respectively. No pointing calibration was required at this observing frequency. For flagging and cross-calibration, we used the Astronomical Image Processing System (AIPS; \citealt{Greisen2003}). The flux scale was also set to \citet{Perley2017AnGHz}. The data were then imaged and self-calibrated in CASA. The final image has an angular resolution of $0.29\arcsec\times0.24\arcsec$ (beam position angle = 45.4\deg), and an off-source RMS noise of $\approx$\,48.1\mujybeam. We use these radio continuum maps to construct the spectral index maps described in Section~\ref{spectral index maps}. \par

\begin{figure*}
\sidecaption
\includegraphics[width=0.65\textwidth]{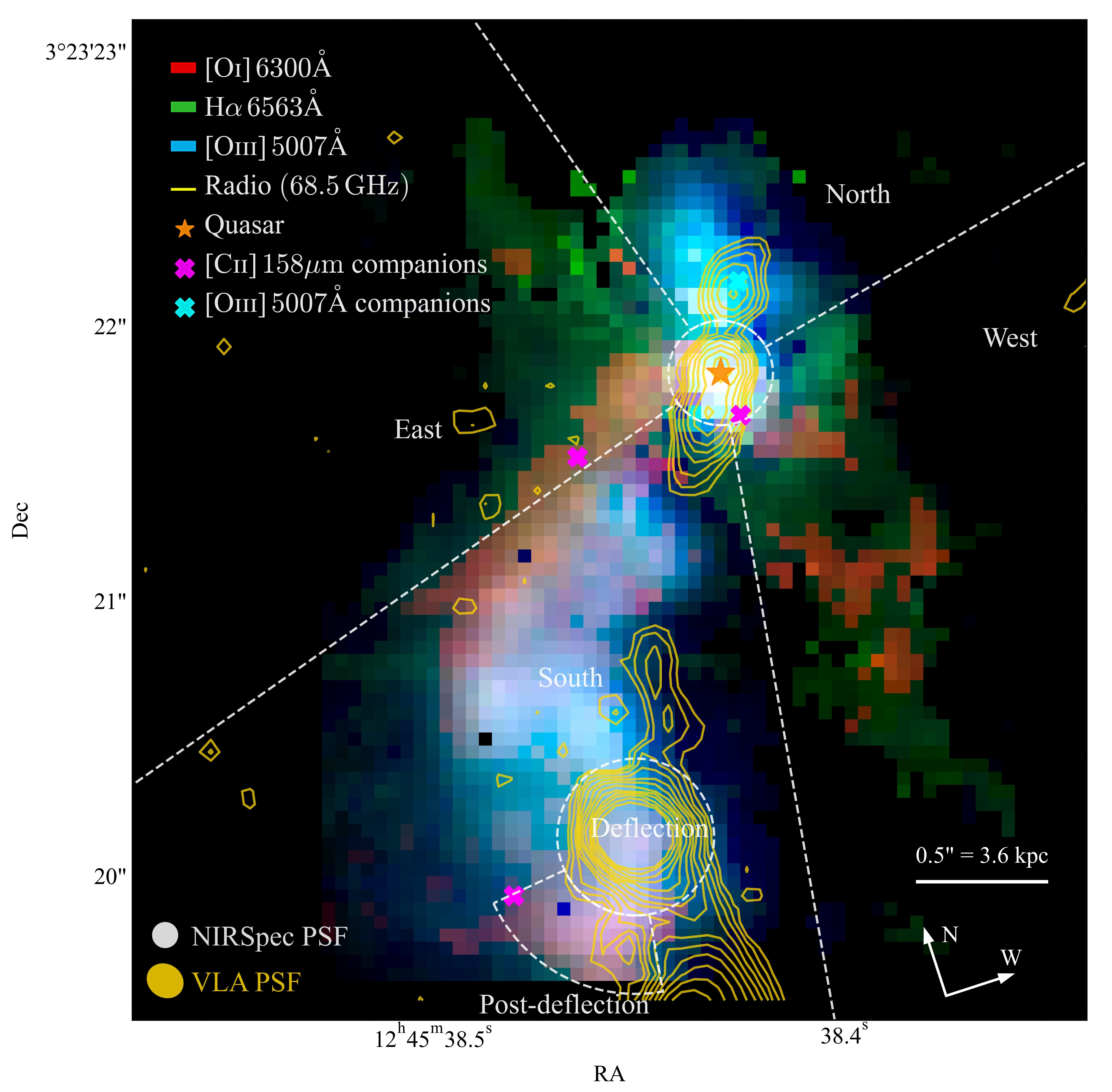}
\caption{An RGB colour image of 4C+03.24 using emission-line maps from NIRSpec IFU data. The red, green and blue channels represent the total flux maps of \Oi, \halpha~and [O\textsc{iii}]\,$\lambda$5007~lines, respectively. The fluxes are normalised to highlight their relative spatial distribution. The golden contours show Ku-band (15\,GHz) radio emission from the VLA. An orange star shows the quasar location. The regions used for ionisation-ratio analysis in the paper are shown and labelled. The shocked gas regions can be traced by the red emission, which traces the low-ionisation \Oi~line, whereas the photoionisation-dominated regions can be traced by the blue-green emission from the \Oiii and \halpha~lines. The [C\textsc{ii}] and \OIII companions from \citet{Wang2025} are shown by magenta and cyan crosses, respectively. The north and west directions are shown at the bottom right.}
\label{4c03_rgb_regions}
\end{figure*}
\section{Emission-line modelling and kinematic classification of the gas}

\subsection{Emission-line modelling}
\label{emission line modelling}

The wavelength range of the NIRSpec data cube covers the major rest-frame optical emission lines used for studies of AGN. The emission-line modelling was performed using \texttt{q3dfit} \citep{Rupke2023Q3dfit:Spectroscopy}, on a spaxel-by-spaxel basis. Below, we summarise the line modelling procedure, and refer the reader to \citet{DallAgnoldeOliveira2026The+03.24} for a detailed description. \par

First, the optical continuum is modelled as a sixth degree polynomial using data from the line-free regions. This continuum model is then subtracted from each spaxel containing continuum emission to obtain a cube containing only emission lines. All emission lines are then modelled using Gaussian functions, assuming that the kinematics of all lines are tied together, i.e. the mean velocity $v_{i}$ and velocity dispersion $\sigma_{i}$ (corrected for spectral resolution) for the $i$\,th component of any two lines are equal. This helps stabilise the fits, and has been used in IFU studies (e.g. \citealt{Vayner2024First3,Rupke2023First0.435,Wang2024JWSTAGN}). Since the mean and median of a Gaussian are equal, we denote $v_{i}$ by $v_{50,i}$ throughout the paper. In regions where the signal-to-noise ratio (SNR) of the \Oiii~line was larger than 3, the modelling was first performed only for the [O\textsc{iii}]~and \hbeta~lines. Since \OIII was the brightest line in most spaxels, this method constrains the gas kinematics with the highest-SNR line. The models were allowed to include up to six Gaussian components. The best-fit models were then selected using the Akaike Information Criterion (AIC), which is designed to yield a lower value for a better fit while penalising the addition of free parameters \citep{Akaike1974AIdentification}. A model with $n+1$ components was preferred over a model with $n$ components only if $\mathrm{AIC}_{n}-\mathrm{AIC}_{n+1}>10$. The best-fit model from the [O\textsc{iii}] and \hbeta~lines was then used to fit the other lines, which ensured that their kinematics were tied together. The other lines fitted were - \Oii, \Niii, \Hei, \hepsilon, \hdelta, \hgamma, \Heii, \Oi, \Nii, \halpha~and \Sii. Tying the kinematics of different lines means that in spaxels where there is mixing between shocks and photoionisation, the components would be a flux-weighted intermediate between the two mechanisms. In spaxels where SNR is less than 3 for the \OIII line, all lines were fitted simultaneously, assuming that they are also kinematically tied to each other. These spaxels mostly lie in the East and West regions shown in Fig.~\ref{4c03_rgb_regions} and have low-SNR spectra. The model used here was allowed to have only one component due to the noisy nature of the spectra. In this case, the weaker lines' component would be driven by the stronger lines' fit. We show representative spectra from spaxels with [O\textsc{iii}] SNR\,$>$\,3 and SNR\,$<$\,3 in Fig.~\ref{spaxel_fit}. All line fluxes used throughout the paper are corrected for dust extinction using the colour excess ($E_{\rm B-V}$) derived from \halpha/\hbeta~ratios by \citet{DallAgnoldeOliveira2026The+03.24}. The $E_{\rm B-V}$ values range from 0.06 to 0.32 with a median of 0.16 mag.\par

The best-fit model maps for all components are shown and described in detail in \citet{DallAgnoldeOliveira2026The+03.24}. In this paper, to understand the ionisation conditions in the source, we group the components based on their $v_{50}$ and $\sigma$ values, as discussed below. Instead of using the component maps to understand the gas kinematics, we construct a map of the flux-weighted average velocity dispersion ($\sigma_\mathrm{avg}$) using the \OIII line models. We define it as $\sigma_\mathrm{avg} = (\sum_{i=1}^{N}f_{i}\sigma_{i}^{2})^{1/2}$, where $f_{i}$ is the fractional flux in the $i$th component, and $N$ is the total number of components in the best-fit model. This map allows us to compare spaxels with different numbers of model components, and is shown in Fig.~\ref{avg sigma map}. We note that any flux-weighted map constructed from an emission line is, to some extent, also ionisation-weighted, since different lines are sensitive to different ionisation mechanisms. \par

\begin{figure*}
\sidecaption
  \includegraphics[width=0.7\textwidth]{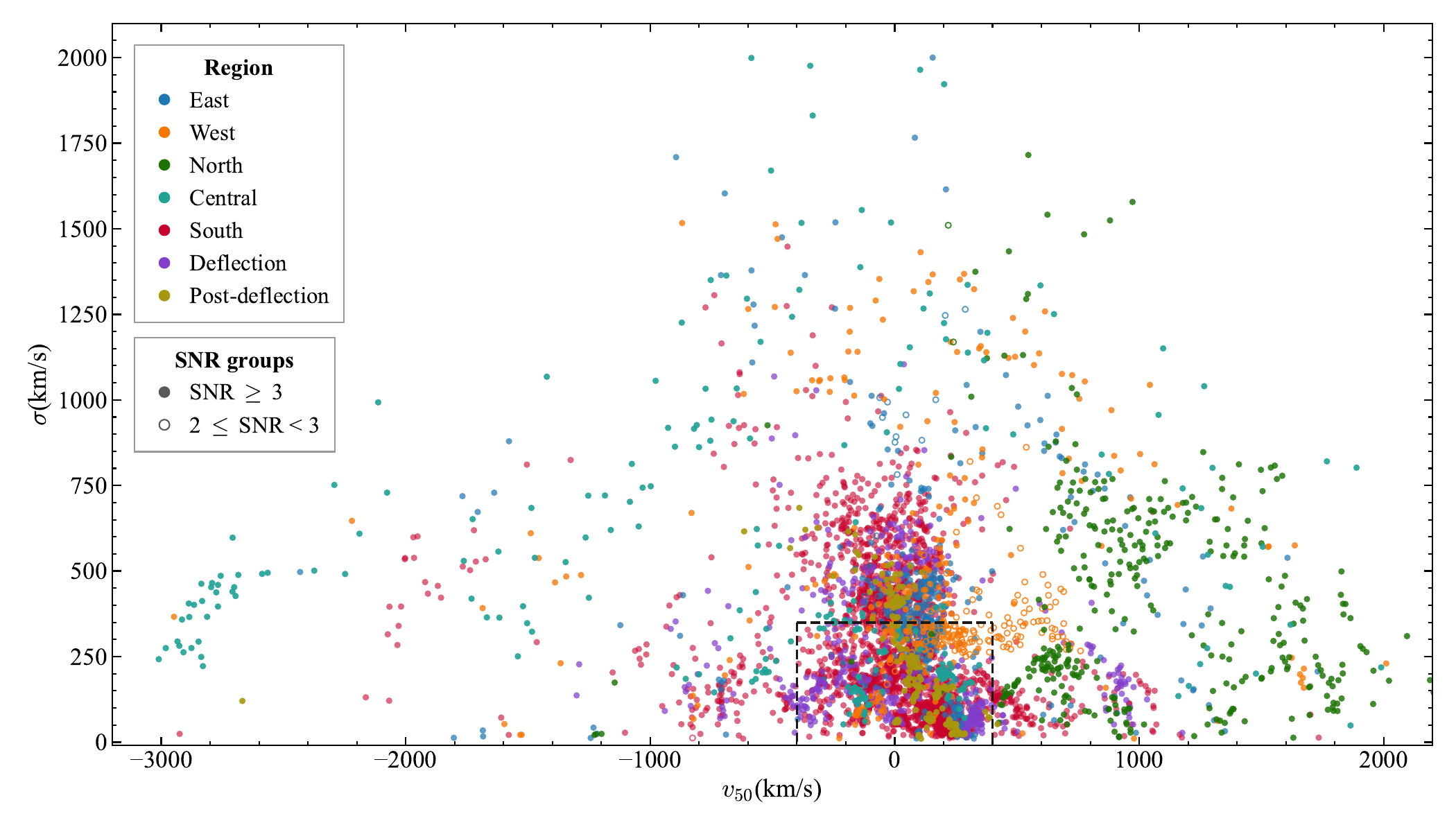}
     \caption{Distribution of $v_{50}$ and $\sigma$ for all components of the \Oiii~line over the entire FoV, coloured by the regions described in Section~\ref{emission line modelling}. Filled and open circles show components with $\rm SNR\geq3$ and $2\leq\rm SNR<3$, respectively. The black dashed lines mark the boundaries separating the systemic and disturbed gas kinematic groups. The values span a large range in both $v_{50}$ and $\sigma$.}
     \label{v50vssigma}
\end{figure*}

We construct an RGB image from the total flux maps of the [O\textsc{iii}], \halpha~and [O\textsc{i}]~lines (Fig.~\ref{4c03_rgb_regions}), which also shows the regions into which we divide the field of view for the analysis in Section~\ref{results}. Throughout the paper we use line components with $\rm SNR\geq2$, except when estimating electron densities (Section~\ref{mass and energetics}), where we require $\rm SNR\geq3$. We adopt this lower threshold, rather than the more typical 3 or 5, because the low-ionisation lines \OI~and \SII, which are key tracers of shock ionisation, are weak in the East and West regions. A threshold of 2 retains the maximum number of components there while still giving reliable fluxes. Across the full field of view, the photoionisation-sensitive \OIII line has 4644 components with $\rm SNR\geq3$ and 198 with $2\leq\rm SNR<3$, whereas the shock-sensitive \OI~has 622 and 435, respectively. Raising the threshold to 3 would therefore significantly reduce the number of \OI~detections in the East and West regions. However, the $2\leq\rm SNR<3$ points occupy the same parameter space in the line-ratio diagrams as the $\rm SNR\geq3$ points (Section~\ref{line ratio diagrams}), so our broader results would not change significantly.

\subsection{Kinematic classification of components}
\label{gas kinematics}

As described above, we fit the emission lines with up to six Gaussian components. The number of components required varies across the FoV: with the maximum number in the Central region near the quasar location and fewer outside it. The component maps, presented in \citet{DallAgnoldeOliveira2026The+03.24}, show sharp jumps in $v_{50}$ and $\sigma$, which indicates that spaxels assigned to the same component are not necessarily physically associated. This makes the maps challenging to interpret. In Fig.~\ref{v50vssigma} we show all components together for the \OIII line, coloured by the region in which they fall. Their $v_{50}$ and $\sigma$ values span a very wide range, making a physical interpretation of individual components difficult. As our main aim is to study the ionisation mechanisms rather than the origin of the surrounding gas, it is not necessary to interpret the individual component maps separately. Instead, we divide the components into two kinematic groups, systemic and disturbed. Components within a group are not necessarily physically related, but this split is sufficient for our purpose.\par

The systemic and disturbed groups are defined based on thresholds in $v_{50}$ and $\sigma$. For $\sigma$, we estimate a threshold for gravitational motion using the dynamical mass argument from \citet{Nesvadba2017GasJets}. Using the virial theorem and assuming a spherical mass distribution, the dynamical mass within the effective radius is given by $M_\mathrm{dyn} = c\sigma_\mathrm{o}^{2}R_\mathrm{eff}/G$ which includes stars, gas and dark matter. Massive galaxies at similar redshifts exhibit low dark matter fractions within the effective radius ($\lesssim$\,0.3; \citealt{Ubler2020ThePerspective,Toft2012DeepPlane}), while HzRGs similarly show low gas fractions ($\lesssim$\,0.1; \citealt{Wang2025Gas-PoorFeedback,Emonts2014CO1-0Sources}). We therefore adopt a conservative upper limit on the dynamical mass within $R_\mathrm{eff}$ of $M_\mathrm{dyn} = 2\times M_\star$. \citet{DeBreuck2010TheSurvey} have estimated the stellar mass of 4C+03.24 to be $M_\star<10^{11.3}$\,M$_{\odot}$. We use $c=5$ \citep{Bender1992DynamicallyProperties} and $R_\mathrm{eff}=3$\,kpc to estimate an upper limit of $\sigma_\mathrm{o}<350$\kms. Assuming that $v_{50}$ traces the bulk motion of the gas, we set a range of $-400<v_{50}<400$\kms for gravitational motion. These limits are based on the observed $v_{50}$ values in the central 3\,kpc region in component 1, which has typical line widths of $\sigma<300$\kms and spatial velocity gradients resembling those of rotating gas. The typical rotation velocities of gas in massive galaxies at these redshifts have also been found to be less than 400\kms (e.g. \citealt{Jones2021The4.45.9,Genzel2020RotationDistributions,Schreiber2018,Turner2017The3.5}).\par

We now split all line components into two groups. Components with $\sigma<350$\kms and $-400<v_{50}<400$\kms are likely tracing gravitational motion and are labelled as systemic. Components with $\sigma\geq350$\kms, $v_{50}\geq400$\kms or $v_{50}\leq-400$\kms are likely tracing non-gravitational motion, and we label them as disturbed. The boundaries between the two groups are shown by the dashed lines in Fig.~\ref{v50vssigma}. We note that these limits are conservative. It is therefore possible that some components located at projected distances of $\sim$$10-15$ kpc from the quasar and falling within the systemic velocity range are in fact disturbed. However, this conservative approach ensures that all components classified as disturbed are robustly identified. Changing the limits by $\pm100-200$\kms does not significantly affect our results.\par
\begin{figure*}
\centering
\includegraphics[width=2\columnwidth]{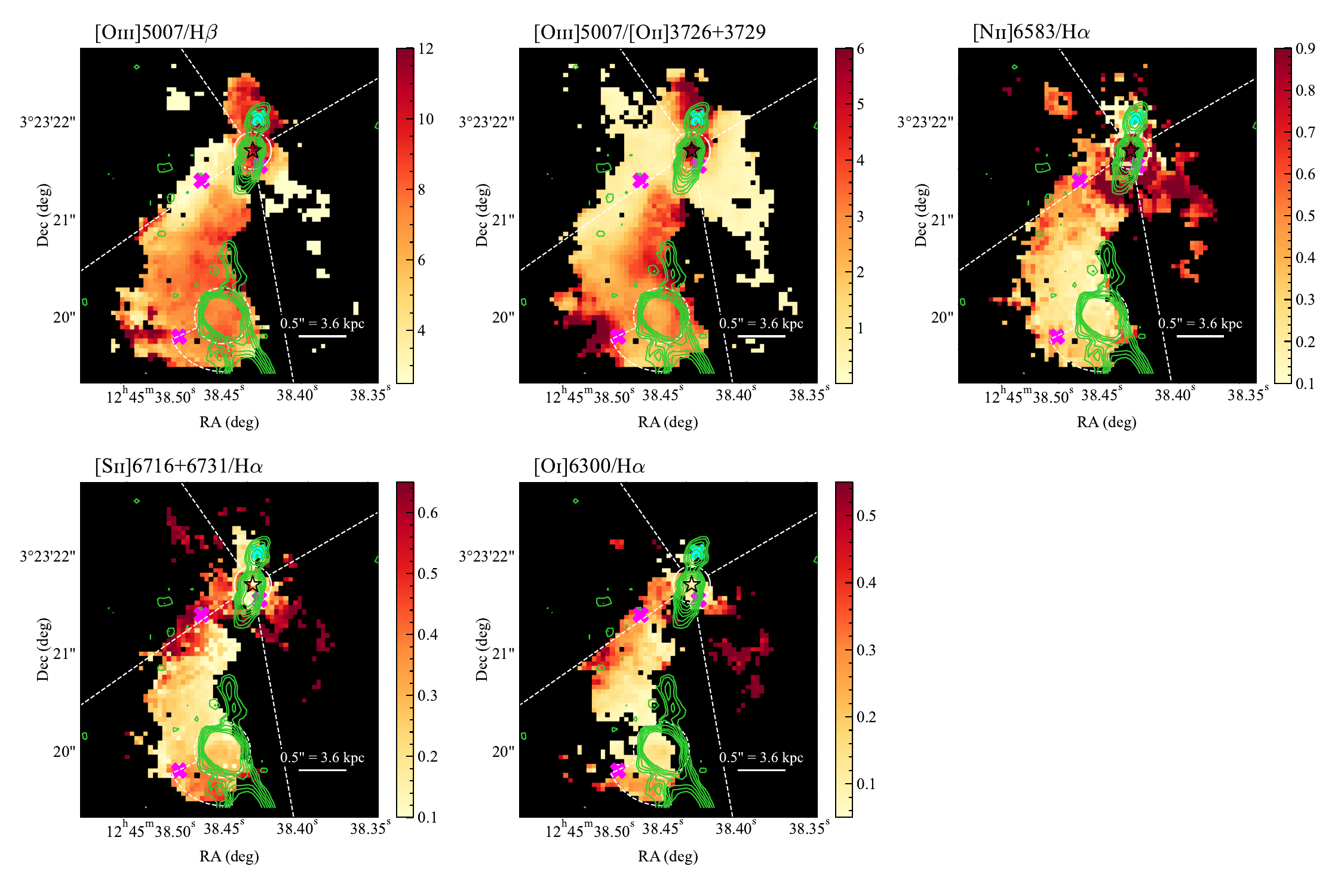}    
\caption{Line-ratio maps for 4C+03.24, calculated using the total flux for each line. The green contours show the 15\,GHz (Ku-band) radio continuum map with contour levels $3\sigma_\mathrm{RMS}\times(\sqrt{2})^{n}$, where $n=0,1,2,\ldots$ and $\sigma_\mathrm{RMS}=4$\,\mujybeam. The regions used for analysis are marked with white dashed lines. The quasar location is marked with an empty star symbol. The [C\textsc{ii}] and \OIII companions from \citet{Wang2025} are shown by magenta and cyan crosses, respectively. The high-ionisation (\oiiihbeta\ and \oiiioii) and low-ionisation (\niihalpha, \siihalpha\ and \oihalpha) ratios differ in their spatial distribution, as we discuss in Section~\ref{results}.}
\label{lineratio_totflux}
\end{figure*} 
\section{Radio spectral index map}
\label{spectral index maps}

To spatially resolve the radio spectral properties of the large-scale emission in 4C+03.24, we constructed radio spectral index maps using the 8.4 and 15\,GHz VLA images described in Section~\ref{vla data}. This requires that both images have the same angular resolution, pixel size, and uv-spacing range. We therefore smoothed the 15\,GHz image to the resolution of the 8.4\,GHz image, i.e., $0.29\arcsec\times0.24\arcsec$, which is then the resolution of the spectral index map. This corresponds to a physical scale of $2.1\times1.7$\,kpc at the target redshift. Since an interferometer is sensitive to emission on angular scales determined by the uv-spacings, we also ensured that the two images are constructed with a similar uv-range. The shortest baselines in both radio datasets are $\approx$50$\rm k\lambda$, ensuring that structure up to $\approx4\arcsec$ is detectable in both images, and the spectra are not artificially steepened due to missing large-scale flux in the 15\,GHz image. \par

Images at different observing frequencies can have position offsets due to phase calibration errors, leading to artefacts in the spectral index maps. It is therefore necessary to correct these offsets and align the images. Ideally, one should use point sources within the FoV to determine the average offsets in RA and Dec and apply these offsets to one of the images. However, since there are no point sources in the FoV, we used the position of the peak flux density of the bright hotspot in the south (S1), which is unresolved in the images, as the reference position. We fitted a 2D Gaussian to this region to determine the peak coordinates for both images and applied the shift to the 15\,GHz image using the CASA task \texttt{IMHEAD}. We also matched its pixel size to that of the 8.4\,GHz image using the task \texttt{IMREGRID}. The positions were matched to better than 0.01 pixels. Finally, we constructed spectral index maps using the task \texttt{IMMATH} in CASA, defining the spectral index as $\alpha_\mathrm{radio} = \mathrm{log}(S_{15\,\mathrm{GHz}}/S_{8.4\,\mathrm{GHz}})/\mathrm{log}(15\,\mathrm{GHz}/8.4\,\mathrm{GHz})$ where $S$ is the flux density of a pixel. We used only emission above the $3\sigma_\mathrm{RMS}$ level. The spectral index map is shown in the right panel of Fig.~\ref{radio map}. We estimate a typical spectral-index error of $\Delta\alpha_\mathrm{radio}\approx0.12$, using only the flux-density scale errors of 5\% for the two images and combining them in quadrature.

\section{Results}
\label{results}
The presence of powerful jets and a quasar in an HzRG makes it ideal for investigating the extent and relative contributions of AGN-driven photoionisation and shock-ionisation in the ambient medium. In this section, we first characterise the gas ionisation mechanism using line-ratio diagrams and compare these with model predictions. We then estimate the mass and kinetic energy of the disturbed gas and determine the fraction of gas disturbed by the quasar's radiation and shocks. Finally, we present the results on the jet deflection and radio spectra of 4C+03.24. 

\subsection{Line ratio diagnostics}
\label{line ratio diag}

Comparing emission-line ratios with models can help determine the gas ionisation mechanism. We first construct maps of line ratios using the total line flux in each pixel, and show them in Fig.~\ref{lineratio_totflux}. Our choice of line ratios is driven by the different ionisation conditions to which they are sensitive. Line ratios involving high-ionisation potential lines, such as [O\textsc{iii}] (35.1\,eV), require a hard radiation field, and therefore \oiiihbeta\ is sensitive to photoionisation at a given metallicity. The \oiiioii\ ratio is sensitive to the ionisation parameter \citep{Kewley2006} and can therefore help determine photoionised regions as well. On the other hand, low-ionisation potential lines like [O\textsc{i}] (13.6\,eV), [S\textsc{ii}] (10.4\,eV) and [N\textsc{ii}] (14.5\,eV) are generated in the radiatively cooling zones behind shocks, and therefore [O\textsc{i}]/H$\alpha$, [S\textsc{ii}]/H$\alpha$ and [N\textsc{ii}]/H$\alpha$ ratios are sensitive to shock ionisation \citep{Dopita1996SpectralGrid,Allen2008TheModels}.\par

We observe high values of line ratios at the quasar location in the \oiiihbeta\ map, which traces photoionisation, and the \oiiioii\ map, which is sensitive to the ionisation parameter \citep{Kewley2006}. This would be expected if the gas were exposed to the quasar's ionising radiation. We also see a conical structure extending to \simi15\,kpc in the south and \simi5\,kpc in the north. This difference could be due to either an asymmetric distribution of gas around the quasar or projection effects. Similar biconical ionisation structures have often been observed in other quasars and Seyfert galaxies (e.g. \citealt{Cracco2016, Das2021,Soto-Pinto2019Outflowing153-G20,Vayner2023FirstHost}). However, lower \oiiihbeta\ and \oiiioii\ ratios are observed along a direction nearly perpendicular to the ionisation cones and inner jet. \par

Along this perpendicular direction, the low-ionisation ratio maps \oihalpha, \siihalpha~and \niihalpha~show larger values. The line-ratio distribution in these maps is remarkably complementary to that discussed above, with elevated low-ionisation line ratios at locations where high-ionisation line ratios are smaller. These low-ionisation lines are sensitive to shock-ionisation, as they are collisionally excited in the post-shock cooling region. Therefore, these elevated values suggest the presence of shocks. Interestingly, slightly elevated \oihalpha~and \siihalpha~ratios are also observed in the region immediately beyond the radio hotspot, after the jet deflects (the Post-deflection region in Fig.~\ref{4c03_rgb_regions}). This region also appears to have slightly lower \oiiioii\ values, suggesting a lower ionisation parameter than its surroundings. Therefore, shocks could also be present here, and could be related to the process that deflects the jet flow. The regions shown in Fig.~\ref{4c03_rgb_regions} were chosen on the basis of the line-ratio distributions described here. We use these regions in the results presented below to understand the ionisation mechanisms present at different locations.\par

\subsubsection{Quasar photoionisation and shock models}
\label{models}
To determine the ionisation mechanism, we compare the line ratios with predictions from photoionisation and radiative-shock models. For photoionisation, we use a dusty, radiation-pressure-dominated photoionisation model from \citet{Groves2004DustyGrids}, calculated with the \texttt{MAPPINGS\,III} code. We use a model with solar metallicity ($Z = Z_\odot$). Solar and super-solar metallicities are quite often observed in HzRGs \citep{Villar-Martin2001GasGalaxies,Dietrich2003QuasarRedshifts,Nagao2006GasNuclei,Matt2009SuzakuGalaxy}. The models have ionisation parameter ($U_\mathrm{0}$) values of $\mathrm{log}(U_\mathrm{0})=0.0, -1.0, -2.0$ and $-3.0$. The power-law index ($\alpha$) which represents the slope of the ionising spectrum takes values of $\alpha=-1.2, -1.4, -1.7$ and $-2.0$. \par

To compare with shock-ionisation models, we use the \texttt{MAPPINGS\,V} radiative shock-models, which predict line ratios for a range of shock velocities \citep{Sutherland2017EffectsModels,Sutherland2018MAPPINGSCode}. We use the models from the 3MdB$^\mathrm{s}$ database\footnote{\url{http://3mdb.astro.unam.mx:3686/}}, described in \citet{Alarie2019}, which include pure shock, pure precursor, and shock+precursor ionisation models. In these models, the radiation from shocks is emitted in the post-shock cooling region. For shocks faster than 100\kms, a preionised precursor can also be observed. This is the gas that has not yet been impacted by the shock front but has been photoionised by the ionising radiation generated by the shock. We explored models spanning a wide range of chemical abundances, pre-shock densities ($n_\mathrm{H, pre}$), magnetic field strengths ($B$), and shock velocities ($v_\mathrm{s}$) in the 3MdB$^\mathrm{s}$ database. Finally, we use a model with chemical abundance set \texttt{Gutkin16\_ISM0d014\_C1d00} ($Z=0.014$) from \citet{Gutkin2016ModellingGalaxies}, and pre-shock densities of $n_\mathrm{H, pre}=10$\cmcube. This low pre-shock density is consistent with the higher observed post-shock densities, because the gas is compressed by the shocks (Sect.~\ref{shock model discussion}). \par
Although the photoionisation model used here was computed with a different version of \texttt{MAPPINGS}, we chose it because it has been widely applied to narrow-line regions in AGN. We note that the version difference can lead to differences in the model grids. \citet{Alarie2019} compared their \texttt{MAPPINGS\,V} shock model grid with the \texttt{MAPPINGS\,III} shock grid of \citet{Allen2008TheModels}. They found similar line-ratio trends, but \oiiihbeta~values up to $\approx$\,0.3\,dex higher in the newer models in some regions of the diagnostic diagrams. Our identification of shocks rests on trends between line ratios and velocities (Sections~\ref{line ratio velocity} and ~\ref{3d diagrams}), rather than small offsets in individual line ratios. Therefore, we do not expect this to affect our conclusions. Further, a recent study by \citet{Zhu2023ANuclei} with \texttt{MAPPINGS\,V} finds that dusty, radiation-pressure-dominated models best reproduce the optical, UV and infrared line ratios of Seyfert galaxies, in agreement with \citet{Groves2004DustyGrids}.

\begin{figure*}[!ht]
    \centering
    \includegraphics[width=2\columnwidth]{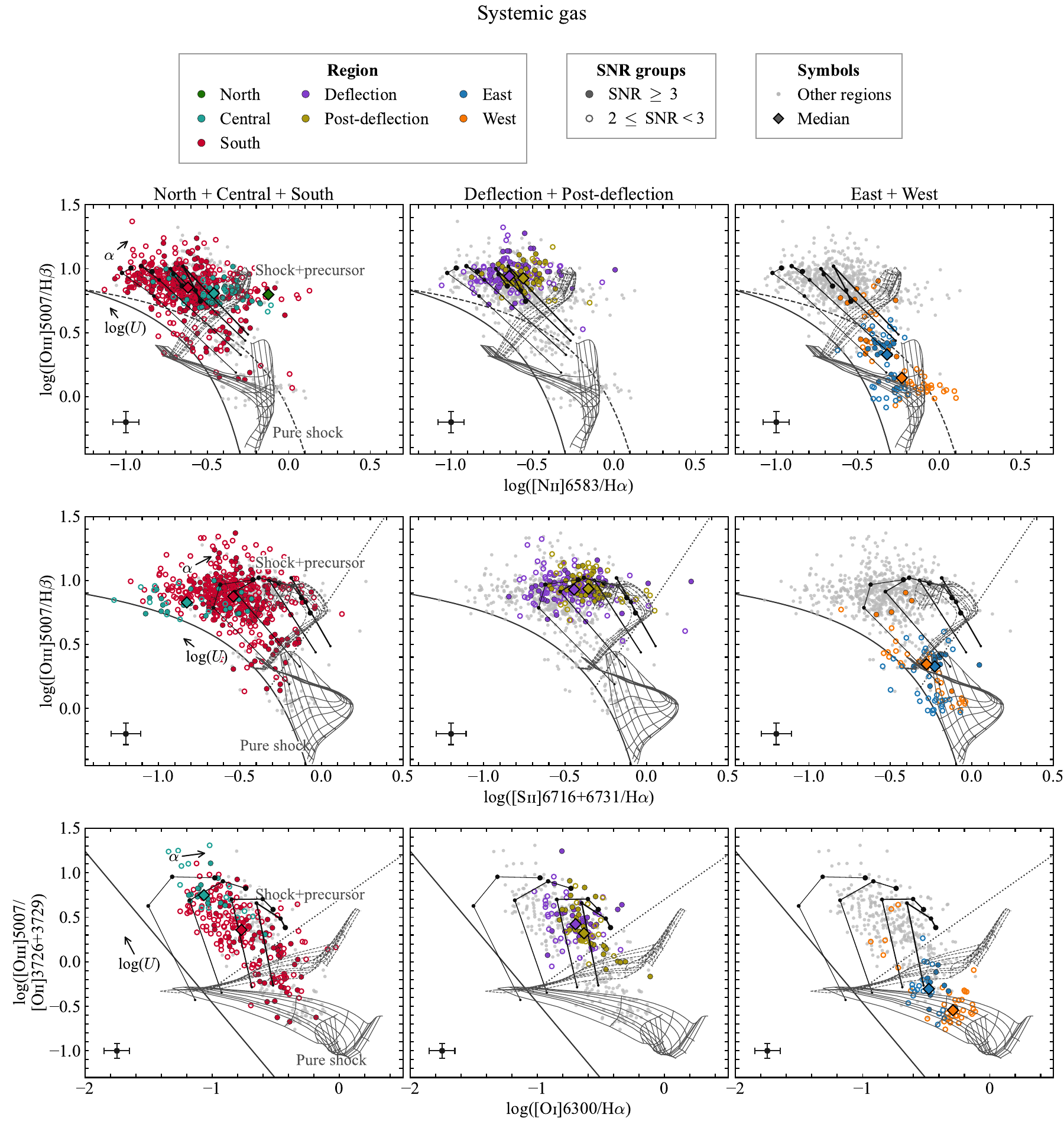}
    \caption{Emission line-ratio diagrams for the systemic gas in each region. Filled and open circles show components with $\rm SNR\geq3$ and $2\leq\rm SNR<3$, respectively, and filled diamonds show the median values. Error bars in the bottom-left corner show the 75th percentile of the error distribution. The black grids show the dusty AGN photoionisation models of \citet{Groves2004DustyGrids}, with circle size increasing with ionisation parameter ($\mathrm{log}(U_\mathrm{0})=-3.0,-2.0,-1.0,0.0$) and line thickness increasing with the slope of the ionising spectrum ($\alpha=-2.0,-1.7,-1.4,-1.2$). Arrows show the direction of increasing $\mathrm{log}(U_\mathrm{0})$ and $\alpha$. The grey solid and dashed grids show the pure shock and shock+precursor models from the 3MdB$^\mathrm{s}$ database \citep{Alarie2019}, for $n_\mathrm{H,pre}=10$\cmcube, the abundance set \texttt{Gutkin16\_ISM0d014\_C1d00}, $v_\mathrm{s}=150$--$950$\kms\ in steps of 100\kms, and $B=0.0001, 0.5, 1.0, 2.0, 3.23, 4.0, 5.0, 10$\microgauss. The solid, dashed and dash-dotted black curves separate the star-forming, composite, Seyfert and LINER regions \citep{Kewley2001,Kewley2006,Kauffmann2008}.}
    \label{bpt_quiesc}
\end{figure*}

\subsubsection{Line ratio vs line ratio diagrams}
\label{line ratio diagrams}
\begin{figure*}
    \centering
      \includegraphics[width=2\columnwidth]{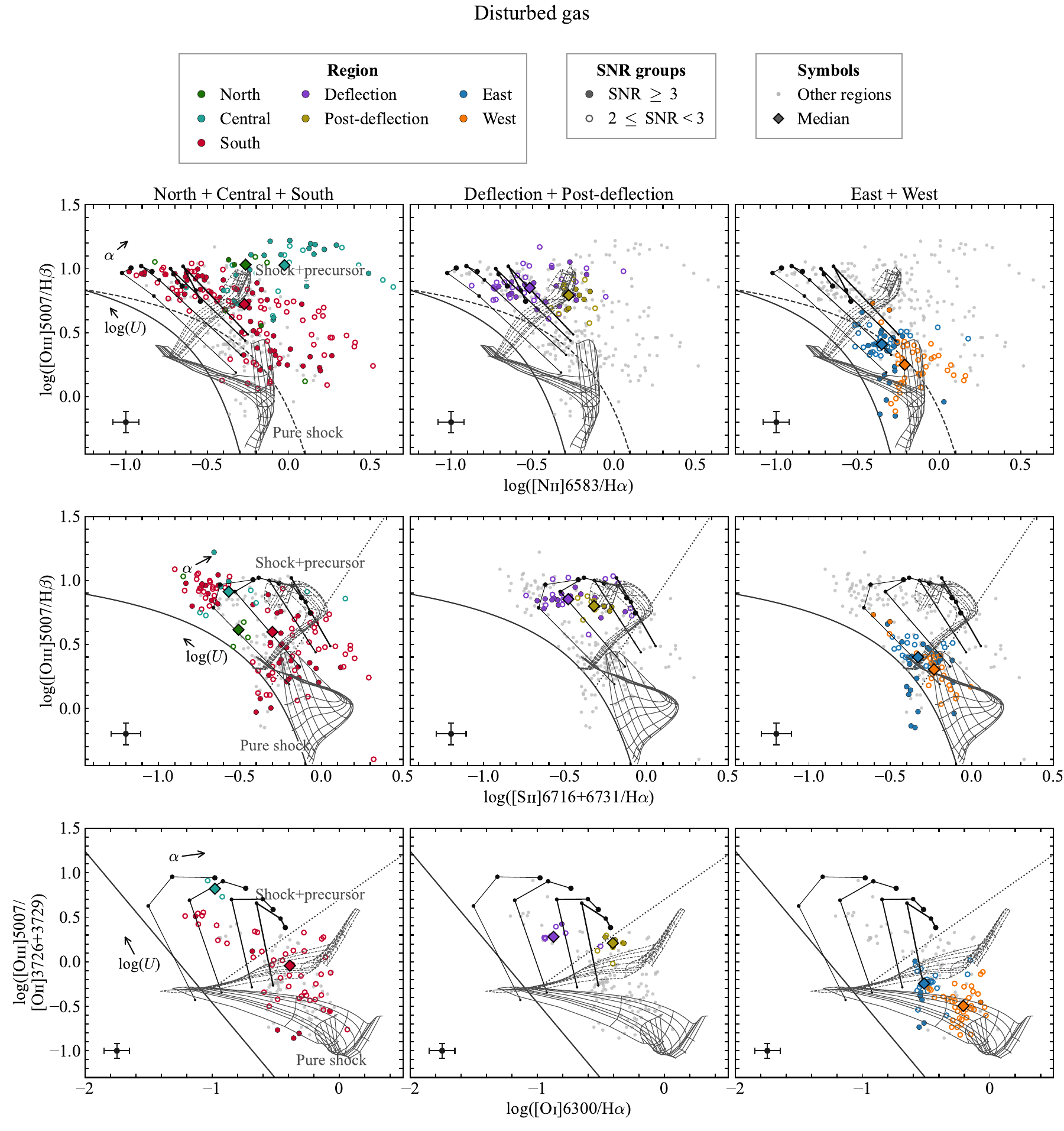}    
    \caption{Same plots as in Fig.~\ref{bpt_quiesc}, but for the disturbed gas described in Section~\ref{gas kinematics}.}
    \label{bpt_dist}
\end{figure*}

Using two line ratios simultaneously provides a powerful diagnostic to determine the ionisation mechanism. Therefore, we construct diagrams using line ratios sensitive to photoionisation and the ionisation parameter (\oiiihbeta~and \oiiioii), and ratios sensitive to shock-ionisation (\siihalpha~and \oihalpha). We present the \oiiihbeta~vs \niihalpha, \oiiihbeta~vs \siihalpha~and \oiiioii~vs \oihalpha~diagrams for the systemic gas in Fig.~\ref{bpt_quiesc} and the disturbed gas in Fig.~\ref{bpt_dist}. We also present the \oiiihbeta~vs \oihalpha~diagrams for the two kinematic groups in Fig.~\ref{bpt_appendix}. The line ratios are calculated for each component of the best-fit model at each pixel. In all diagrams involving line ratios, points with $\rm SNR\geq3$ and $2\leq\rm SNR<3$ are marked separately. It can be seen that the quasar photoionisation and shock models overlap in some regions of these diagrams, and have the largest separation in the \oiiioii~vs \oihalpha~diagram. We compare the ratios across different regions with model predictions to constrain the ionisation mechanism and assess which models best reproduce the observed values across the four diagnostic diagrams using a consistent set of model parameters.\par
In these plots and for the rest of the paper, whenever we discuss the North region, we exclude spaxels within a circular region of 0.2$\arcsec$ radius, centred on the \Oiii~companion identified by \citet{Wang2025} (Fig.~\ref{4c03_rgb_regions}). We do this to avoid contamination of the line ratios and other derived quantities by this companion. \par

\paragraph{Systemic gas:} The line ratios of this group (Fig.~\ref{bpt_quiesc}) show a large spread from the top left to the bottom right of the diagrams, which suggests mixing of ionisation mechanisms. Nevertheless, most points in the Central, South, Deflection, and Post-deflection regions agree well with the quasar photoionisation models of similar $U_\mathrm{0}$ and $\alpha$ values across the different line-ratio diagrams. In the Central region, \niihalpha\ is slightly higher than in the other regions. This could be due to the Central region having a higher metallicity than the extended gas around the galaxy, as \niihalpha\ is also sensitive to metallicity \citep{Groves2006Emission-lineNuclei}. Super-solar metallicities have been reported before in HzRGs \citep{Villar-Martin2001GasGalaxies,Dietrich2003QuasarRedshifts,Matt2009SuzakuGalaxy}. Overall, the gas in these regions is predominantly ionised by the quasar's radiation within the ionisation cone. For the North region, we do not have enough points to perform a reliable classification.\par

We also find that some points in the South, Deflection and Post-deflection regions have elevated \oihalpha\ ratios that are better explained by shock+precursor models, with shock velocities up to 250\,\kms. Therefore, although the majority of the systemic gas in these regions is photoionised by the quasar, there could also be some contribution from shocks. We note that precursor emission is significant only at shock velocities $>$\,100\,\kms \citep{Dopita1995SpectralDiagrams,Allen2008TheModels}, and that these points mostly have $\sigma>100$\kms (see further in Section~\ref{line ratio velocity}). \par

In the East and West regions, the line ratios show significantly lower \oiiihbeta\ and \oiiioii, but higher \niihalpha, \oihalpha\ and \siihalpha\ than in the other regions, thereby separating them on the diagrams. They also show a bimodal distribution, forming two subgroups. The first can be explained only by pure shock models with $v_\mathrm{s}=200-300$\kms. The second sub-group shows slightly elevated \oiiihbeta\ and \oiiioii\ across all four diagrams. These ratios can result from mixing between shocks and quasar photoionisation, or between shock and shock+precursor emission. Mixing with quasar photoionisation is possible since these points lie close to the edge of the ionisation cone, as we discuss later in Sections~\ref{line ratio velocity} and \ref{3d diagrams}. Overall, we conclude that shocks likely dominate the gas ionisation in the East and West regions. \par

\paragraph{Disturbed gas: }For the disturbed gas components in Fig.~\ref{bpt_dist}, we find that most of the points in the North region can be explained by quasar photoionisation models, consistently across all diagrams. Line ratios in the Central region are generally consistent with photoionisation models, but the \niihalpha~values are significantly higher than predicted. Photoionisation models with $Z=2\,Z_{\odot}$ could explain these elevated \niihalpha~values, but such a large jump in the gas-phase metallicity within a galaxy is highly unlikely. This jump is also much larger for the disturbed gas than for the systemic gas. This positive correlation with the gas velocity could be due to the presence of shocks in this region, but it is not possible to confirm this without more points in the other diagrams. We discuss this further in Section~\ref{3d diagrams}.\par

The South region shows a bimodal line-ratio distribution, with points overlapping with photoionisation and shock+precursor models. Although precursor emission from shocked gas could explain some of the points, this could also be a result of mixing between quasar photoionisation and shocks. Alternatively, these points could be from the same shock-ionised gas as in the East region and could be included in the South region due to projection effects. Similarly, for the Deflection region, the ratios overlap with both photoionisation and shock+precursor models, whereas for the Post-deflection region, the ratios overlap with shock+precursor models only (although the number of points is small). As in the South region, this overlap could also be a result of mixing between quasar photoionisation and shocks. We discuss this further using line ratio vs velocity diagrams in Section~\ref{line ratio velocity}. \par

The disturbed gas in the East and West regions shows a distribution similar to that of the systemic gas, and the majority of points agree with shock and shock+precursor models. This strongly suggests that shocks are the dominant ionising mechanism in these regions. The \oiiihbeta\ and \oiiioii\ ratios are consistently higher in the East than in the West region, whereas \niihalpha, \siihalpha\ and \oihalpha\ are lower. Again, this could result from mixing between different ionisation mechanisms. We discuss this further in Section~\ref{discussion}. \par

\begin{figure*}
\centering
\includegraphics[width=2\columnwidth]{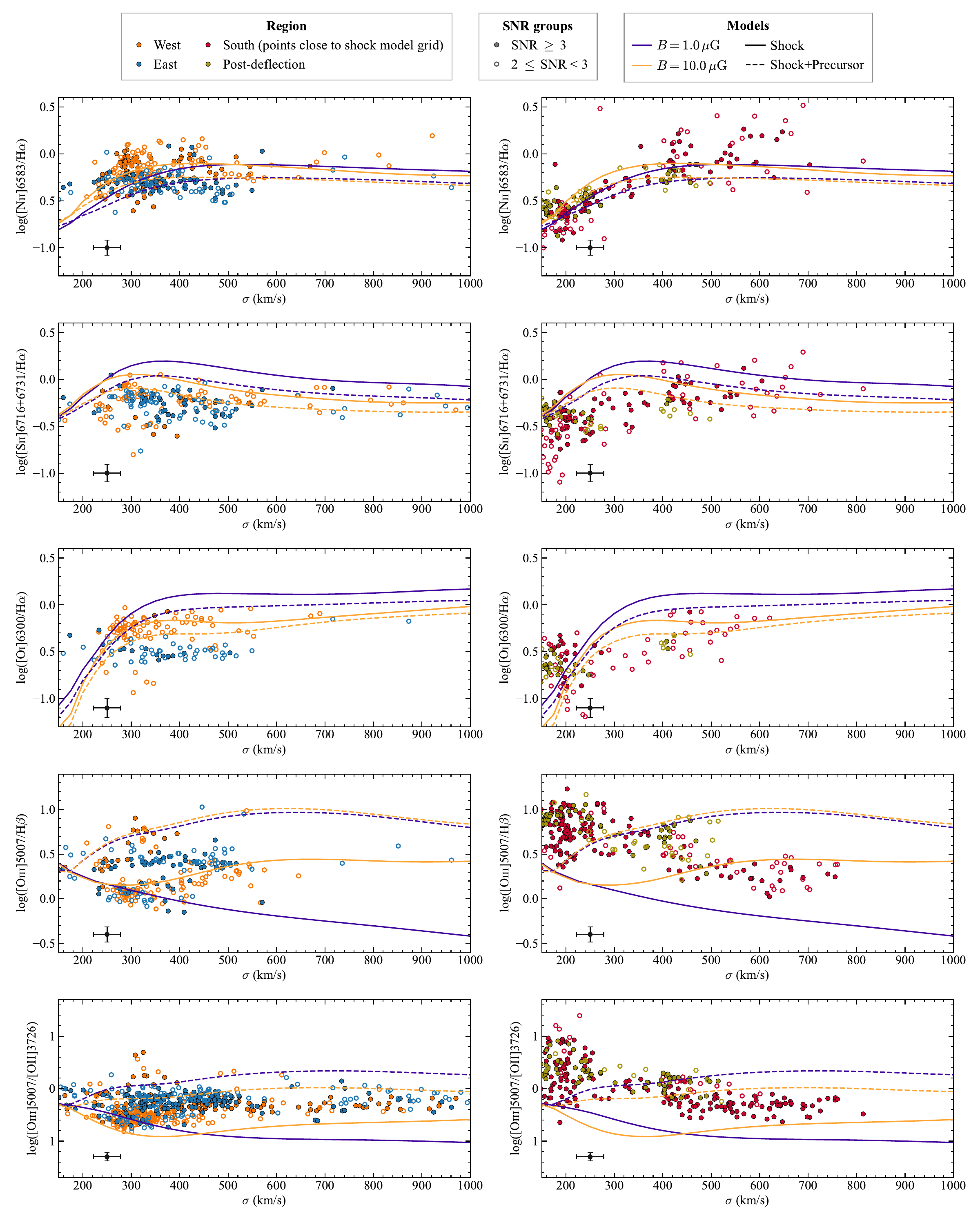}
\caption{Line ratio vs velocity dispersion ($\sigma$) diagrams for the East, West, South and Post-deflection regions. For the South region, we show only points that are close to the shock model grid in the line-ratio diagrams in Section~\ref{line ratio diagrams} and lie on the boundary with the East region in Fig.~\ref{line class map}. Filled and open circles show components with $\rm SNR\geq3$ and $2\leq\rm SNR<3$, respectively. The curves show pure shock and shock+precursor models with $B = 1$ and 10 \microgauss~and $n_\mathrm{H, pre}=10$\cmcube. Error bars in the bottom-left corner indicate the 75th percentile of the error distribution.}
\label{ratio_vel}
\end{figure*}

\subsubsection{Line ratio vs velocity diagrams}
\label{line ratio velocity}
A strength of the radiative shock models is that they can predict the line ratios as a function of shock velocity \citep{Dopita1995SpectralDiagrams,Dopita1996SpectralGrid,Allen2008TheModels}. Differences between model predictions can then help disentangle mixing between different ionisation mechanisms. In this section, we attempt to do this using the shock model predictions. We use the velocity dispersion of the components ($\sigma$) as a proxy for the shock velocity \citep{Rupke2023,Vayner2025PowerfulUniverse}, but we note that the observed $\sigma$ can be lower than the shock velocity due to projection effects. The gas velocity dispersion does not represent the true shock velocity, but is proportional to it. In Fig.~\ref{ratio_vel}, we plot the line ratios vs the velocity dispersion of the components, with $\rm SNR\geq3$ and $2\leq\rm SNR<3$. We also plot the pure shock and shock+precursor models, for $B=1$ and 10\microgauss. The abundance set and pre-shock density are the same as in Fig.~\ref{bpt_quiesc}. \par 

Both shock and shock+precursor models predict that low-ionisation ratios -- \niihalpha, \oihalpha, and \siihalpha -- increase with shock velocity, although their absolute values depend on the model parameters. A correlation between these ratios and velocity therefore points to the presence of shocks, but alone it cannot reveal which mechanisms are mixed. However, the high-ionisation ratios (\oiiihbeta\ and \oiiioii) as functions of velocity, can help distinguish shock and shock+precursor mixing from shock and quasar photoionisation mixing. In pure shocks, these ratios remain roughly constant or decrease with velocity, depending on the magnetic field strength (Fig.~\ref{ratio_vel}). Shock+precursor models can reach higher \oiiihbeta\ and \oiiioii\ than pure shocks, but only at velocities $\gtrsim$\,200\,\kms. On the other hand, quasar photoionisation can produce even higher values at even lower velocities. We can therefore expect that where shocks mix with shock+precursor emission, \oiiihbeta\ and \oiiioii\ would vary little with velocity and become high only at large velocities. Where shocks mix with quasar photoionisation, these ratios could be high even at low velocities ($\lesssim$\,200\,\kms) and low at higher velocities.\par
\begin{figure*}
    \centering
      \includegraphics[width=2\columnwidth]{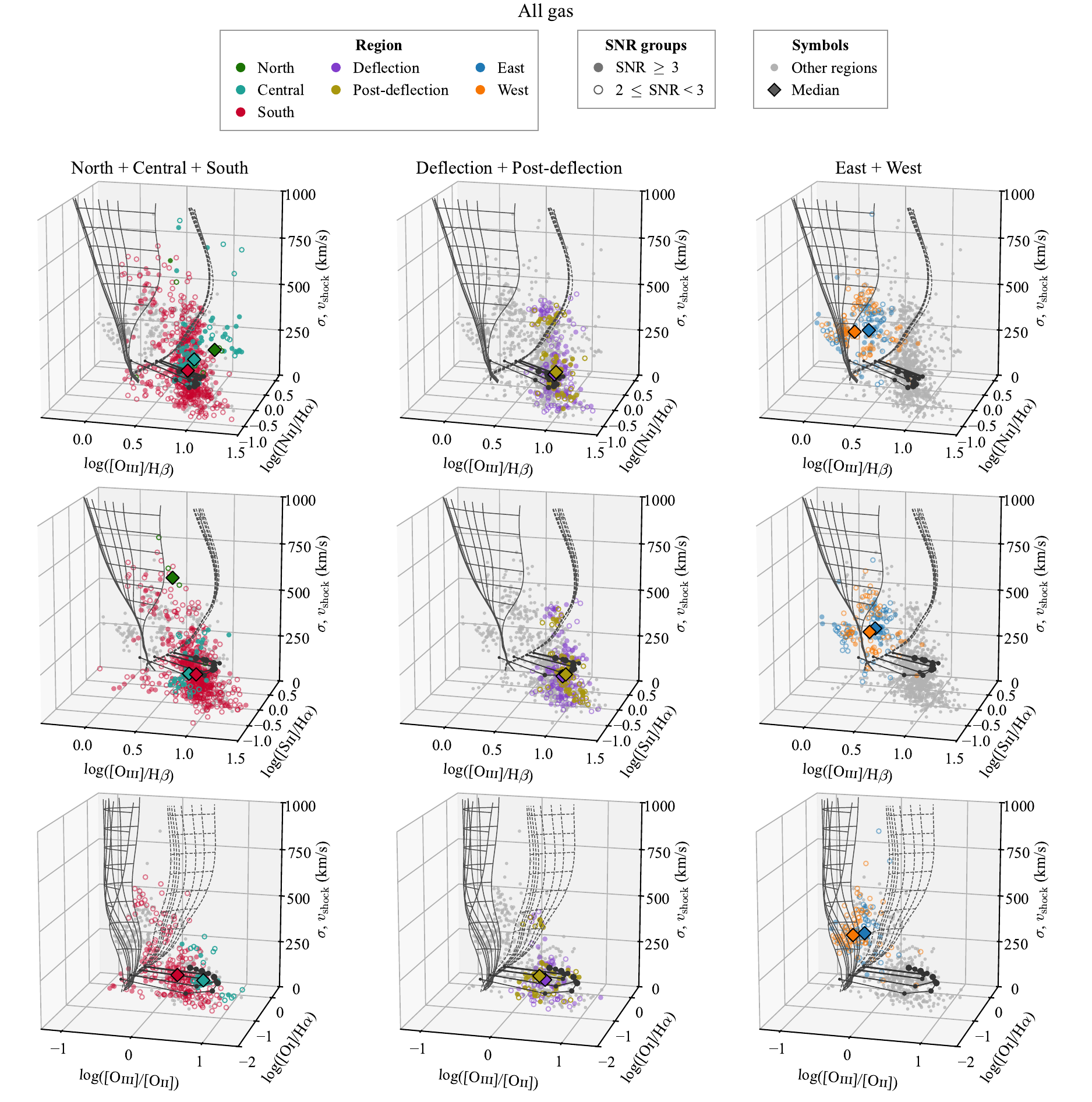}
    \caption{3D diagrams with line ratios and velocities for gas in both systemic and disturbed groups. Filled and open circles show components with $\rm SNR\geq3$ and $2\leq\rm SNR<3$, respectively, and filled diamonds show the median values. For the gas components, velocity dispersion ($\sigma$) is shown on the $z$-axis. For the shock and shock+precursor models, the shock velocity is shown along the $z$-axis. For the quasar photoionisation model, the median velocity dispersion is shown on the $z$-axis, as described in Section~\ref{3d diagrams}.}
    \label{bpt_3d}
\end{figure*}
We first use these diagrams to study the mixing in the South and Post-deflection regions described in the previous section. In Fig.~\ref{ratio_vel}, we show points from the South region that lie close to the shock model grids in Figs.~\ref{bpt_quiesc} and \ref{bpt_dist}. We find that the \niihalpha, \siihalpha\ and \oihalpha\ ratios agree very well with a shock model of $B = 10$\,\microgauss. However, the \oiiihbeta\ and \oiiioii\ ratios are high at low velocities, and lower at high velocities. This trend would be expected from mixing between shocks and quasar photoionisation, as described above. These points also lie close to the edge of the ionisation cone (see Fig.~\ref{line class map} and Section~\ref{3d diagrams}), which could explain the observed mixing. For the Post-deflection region, we observe similar trends. The \niihalpha, \siihalpha\ and \oihalpha\ ratios increase with velocity, whereas \oiiihbeta~and \oiiioii~decrease. Therefore, we conclude that these trends are likely a result of mixing between shocks and quasar photoionisation in both South and Post-deflection regions.\par 

In the East region in Fig.~\ref{ratio_vel}, we find that shock+precursor models with $B = 10$\,\microgauss~best explain the \niihalpha, \siihalpha\ and \oihalpha\ ratios, within the typical uncertainties. However, the \oiiihbeta\ and \oiiioii\ ratios lie between the shock and shock+precursor models. This indicates mixing between shock and shock+precursor emission in this region. The line ratios in the West region are best explained by shock models with $B = 10$\,\microgauss, except for the \oiiioii\ ratio and a few points in the \oiiihbeta\ diagram, which could be due to some mixing with shock+precursor emission.\par

\subsubsection{3D diagnostic diagram}
\label{3d diagrams}

We now combine two line ratios with gas velocity dispersion to construct three-dimensional (3D) diagnostic diagrams that can shed more light on the ionisation mechanisms in 4C+03.24. Such 3D diagrams have been used recently by \citet{Zhu2025AGalaxies} to separate star-forming, AGN-photoionised and shock-ionised regions using IFU data (see also \citealt{DAgostino2019AData,DAgostino2019Separating1068,Johnston2023BeyondSurvey}). Our 3D diagnostic diagrams are shown in Figs.~\ref{bpt_3d} and \ref{bpt_appendix}, where the $x$ and $y$ axes are line ratios, and the $z$-axis is velocity dispersion ($\sigma$). Since we use $\sigma$ as a proxy for the shock velocity, we plot the shock and shock+precursor model grids with the shock velocities from the models. For the quasar photoionisation models, we use the data to define the velocity dispersion, similar to the approach of \citet{Zhu2025AGalaxies}. We identify points that lie within the photoionisation model grid in all four 2D line-ratio diagrams (Figs.~\ref{bpt_quiesc}, \ref{bpt_dist} and \ref{bpt_appendix}), defining them as pure photoionisation points, and estimate their median $\sigma$ value. We use this value, $\sigma_{\rm median}=181$\,\kms, as the velocity dispersion of the photoionisation models in the 3D diagrams.\par

The advantage of using two line ratios and velocity simultaneously is that models are much more clearly separated. In Fig.~\ref{bpt_3d}, the South and Central region points are mostly localised around the photoionisation models, consistent with what we found above. However, it can be clearly seen that some points in the South region lie between the shock and photoionisation models, closer to the shock+precursor model. Interestingly, some Central region points also lie close to the shock+precursor models, suggesting that these points could have shock-associated emission. There are not enough points for a reliable classification again in the North region. For the Deflection and Post-deflection regions, the bimodality in the distribution is much clearer in the 3D diagram. Most points agree well with photoionisation models, but there is a small group that overlaps with the shock+precursor model. As in the Post-deflection region, it is likely that some points in the Deflection region have mixing between shocks and photoionisation. Both these regions also lie in the ionisation cone of the quasar. \par

The East and West regions have the clearest agreement with shock model grids out of all regions in the 3D diagram, which provides strong evidence for the presence of shocks here. The East region points lie closer to the shock+precursor models than those of the West region, due to their slightly higher \oiiihbeta~and \oiiioii, which could be due to some precursor emission here. The intermediate line ratios observed for the East region could also be a resolution effect. In their study of the nearby galaxy NGC\,5728 at $z\approx0.01$, \citet{Zhu2025AGalaxies} found that points exhibiting a mixture of shock and shock+precursor emission and lying between the two models were clearly separated into shocks and shock+precursor emission with higher angular resolution data. It is possible that the mixing we observe in 4C+03.24 is an effect of spatial resolution, and that we cannot spatially separate shock- and shock+precursor-dominated regions.

\begin{figure}
\includegraphics[width=\columnwidth]{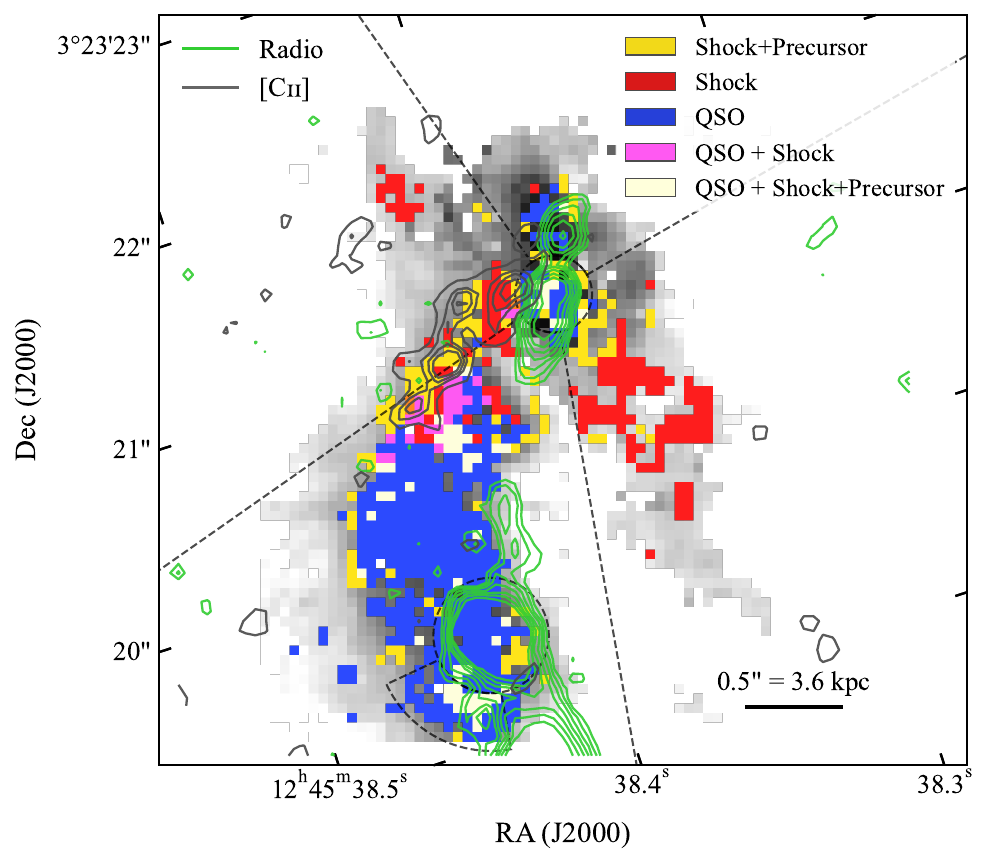}    
\caption{Map of the ionisation mechanism classification from Section~\ref{3d diagrams}. Blue, red, and yellow colours indicate quasar photoionisation, shock, and shock+precursor classifications, respectively. Pixels with multiple components of different classifications are also indicated in the legend. Green contours show the 15\,GHz radio emission and black contours show the [C\textsc{ii}] emission from ALMA, reported by \citet{Wang2025}. The background greyscale image is the total \halpha~flux map and indicates the extent of the ionised gas. The black dashed lines show the regions used in the paper.}
\label{line class map}
\end{figure}

Finally, we map the spatial distribution of the ionisation mechanisms. This map is mainly for visualisation, as individual component classifications are not fully reliable. We classify every component in spaxels with sufficient SNR and line detections. In each of the four 3D diagrams (Figs.~\ref{bpt_3d} and~\ref{bpt_appendix}), we assign each component the classification of the nearest of the three model grids. We then give a component the classification it has in the majority of the diagrams. Very few components (\simi40 of \simi1200) are tied; these ties are resolved using the priority order \oiiihbeta\ vs \niihalpha, \oiiihbeta\ vs \siihalpha, \oiiioii\ vs \oihalpha, and \oiiihbeta\ vs \oihalpha. We then construct an RGB image of all spaxels, shown in Fig.~\ref{line class map}, where red, yellow and blue denote shock, shock+precursor and quasar photoionisation, respectively. Spaxels with several components of different classifications show mixed colours. It is clear that the majority of the shocked gas lies along a direction perpendicular to the ionisation cone, with some along the cone edge in the South region. Shock+precursor emission is more common in the East than in the West, and shocked gas in the East overlaps with the extended [C\textsc{ii}] emission here, detected by \citet{Wang2025}. A few spaxels in the Deflection and Post-deflection regions are also classified as shock+precursor. This classification cannot, however, distinguish shock+precursor emission from a mixture of shocks and quasar photoionisation (see Section~\ref{ionising mechanism discussion}).\par

\subsection{Mass and energetics}
\label{mass and energetics}
Having classified the gas in different regions by its line ratios, we now quantify the masses and energies of the shocked and photoionised gas in the system. To estimate the mass of ionised gas, we use the following relation \citep{Osterbrock2006}:

\begin{ceqn}
\begin{align}
    M = \frac{1.4\,m_\mathrm{p}\,L_\mathrm{H\alpha}}{n_{e}\,j_\mathrm{H\alpha}},
\end{align}
\end{ceqn}

\noindent where $L_\mathrm{H\alpha}$ is the dust-corrected \halpha~luminosity, $m_\mathrm{p}$ is the proton mass, $n_{e}$ is the electron density and $j_\mathrm{H\alpha}$ is the \halpha~line emissivity, all in cgs units. For an electron temperature of $10^{4}$\,K and $n_{e}$ between 100 and 1000\,\cmcube, $j_\mathrm{H\alpha} = 3.53\times10^{-25}$\,erg\,cm$^{3}$\,s$^{-1}$.\par
\begin{figure}
\includegraphics[width=\columnwidth]{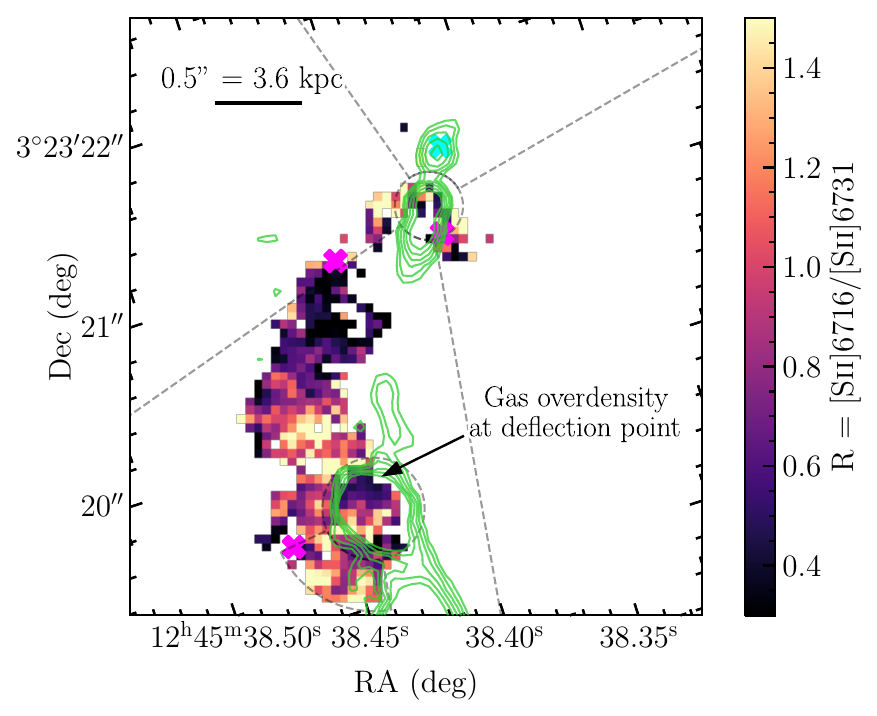}    
\caption{Map of the [S\textsc{ii}] doublet ratio \siiratio for 4C+03.24. Green contours show the 15\,GHz radio emission. Very low values of the ratio, corresponding to an electron overdensity, are observed at the jet deflection point. Magenta and cyan crosses mark the locations of the [C\textsc{ii}] and \OIII companions, respectively. The black dashed lines show the regions used in the paper.}
\label{sii ratio map}
\end{figure}
The electron density is an important free parameter in the mass equation. We estimate the electron density for all regions using the \Sii~doublet ratio $R=F_\mathrm{tot}(6716\mathrm{\AA})/F_\mathrm{tot}(6731\mathrm{\AA})$ and the relation from \citet{Sanders2015} for $z\sim2.3$ galaxies. We use the [S\textsc{ii}] ratio map made using the total flux of each line in a spaxel, as shown in Fig.~\ref{sii ratio map}. The relation between $R$ and $n_{e}$ is well known to have low and high-density limits. It saturates, approaching these limits asymptotically, at around $R=1.43$ ($n_{e}\sim10$\cmcube) and $R=0.5$ ($n_{e}\sim10^{4}$\cmcube). Near these limits, a small change in $R$ can lead to a large change in $n_{e}$. Even with an SNR $\geq3$ cut, densities in individual spaxels may have large errors. Therefore, we use a representative statistic of the $R$ distribution in each region rather than estimating densities at every pixel. For every region shown in Fig.~\ref{sii ratio map}, we estimate the median value of $R$, convert it to $n_{e}$ and list the results in Table~\ref{region_info_table}. We calculate the density errors from the median uncertainty of the [S\textsc{ii}] ratio in each region. We find that the electron densities of the regions range from $\sim$300 to 1400\cmcube and use these values to estimate the ionised gas mass for each region. It is interesting to note that the density in the Deflection region is more than four times that of the Post-deflection region. We discuss this further in Section~\ref{discussion}. We then estimate the kinetic energy in the gas using: 
\par
\begin{ceqn}
\begin{align}
    E_\mathrm{kin} = \frac{1}{2}M\,\Biggl(v^{2}+3\sigma^{2}\Biggr),
\end{align}
\end{ceqn}

\noindent where $v$ is the bulk velocity of the disturbed gas, and $\sigma$ is a measure of the turbulence. Two approaches are commonly used to estimate kinetic energy. The first takes the component centroid velocity as the bulk velocity ($v=v_{50}$) and attributes the line broadening to turbulence through the velocity dispersion $\sigma$, ignoring projection effects \citep{Holt2006,Santoro2020,Murthy2022}. This is conservative and gives a lower limit on the kinetic energy. The second attributes the broadening entirely to projection, so the maximum observed velocity is the true bulk velocity ($v=v_\mathrm{max}$, $\sigma=0$; \citealt{Rose2018}). A common choice is $v_\mathrm{max}=v_{98}$, the velocity enclosing 98\% of the line flux \citep{Rupke2013}, which for a Gaussian component is $v_{50}+2\sigma$. However, for the low-SNR lines in our shock-dominated East and West regions, the $v_\mathrm{max}$ approach can overestimate the kinetic energy \citep{Veilleux2020}. We therefore adopt the first approach.\par
We estimate a total ionised gas mass of $M_\mathrm{ion} = (6.5\pm1.0)\times10^{8}$\,M$_{\odot}$ and a kinetic energy of $E_\mathrm{kin} = (8.1\pm1.1)\times10^{57}$\,erg for the entire system. Kinematically disturbed gas makes up $\approx$\,57\% of the mass but $\approx$\,94\% of the energy, and therefore dominates the energetics of the warm ionised gas. To isolate the gas associated with shocks, we conservatively consider only the East and West regions, where the line ratios are always consistent with the shock and shock+precursor models presented above. These regions contain a mass of $(1.9\pm0.4)\times10^{8}$\,M$_{\odot}$ and a kinetic energy of $(2.6\pm0.5)\times10^{57}$\,erg, roughly 30\% of the system's total ionised gas mass and kinetic energy. Shocked gas is therefore a substantial component of the system. This fraction is likely a lower limit, since we exclude spaxels in other regions where shocks mix with quasar photoionisation.\par

\begin{table}[!ht]
\centering
\caption{Electron density and kinetic energy surface density of regions.}
         \label{region_info_table}
\renewcommand{\arraystretch}{1.25}
\setlength{\tabcolsep}{4pt}
\begin{tabular}{ccc}
    \hline
    \noalign{\vspace{0.05cm}}
    \hline
    \noalign{\smallskip}
     Region & $n_{e}$$^{(a)}$&  $\Sigma_\mathrm{kin}$$^{(b)}$\\
    \noalign{\smallskip}
      & [\cmcube] & [erg kpc$^{-2}$]\\
    \noalign{\smallskip}
    \hline
    \hline
    \noalign{\smallskip}
    \noalign{\smallskip}
    Central & $471\pm127$ & $(4.8\pm1.4)\times10^{56}$\\ 
    \noalign{\smallskip}
    \noalign{\smallskip}
    South & $1345\pm410$ & $(8.1\pm2.5)\times10^{54}$\\ 
    \noalign{\smallskip}
    \noalign{\smallskip}
    East & $898\pm245$ & $(3.1\pm0.9)\times10^{55}$\\ 
    \noalign{\smallskip}
    \noalign{\smallskip}
    West & $635\pm168$ & $(3.2\pm0.9)\times10^{55}$\\ 
    \noalign{\smallskip}
    \noalign{\smallskip}
    Deflection & $1380\pm424$ & $(1.7\pm0.5)\times10^{55}$\\ 
    \noalign{\smallskip}
    \noalign{\smallskip}
    Post-deflection & $323\pm95$ & $(2.0\pm0.6)\times10^{54}$\\ 
    \noalign{\smallskip}
    \noalign{\smallskip}
    North & -- & $(8.7\pm2.7)\times10^{55}$\\ 
    \noalign{\smallskip}
    \noalign{\smallskip}
    \noalign{\smallskip}
   
    \hline
    \noalign{\vspace{0.05cm}}  
    \hline
    \end{tabular}
   \tablefoot{$^{(a)}$ The electron density estimated from the median ratio $R=F_\mathrm{tot}(6716\mathrm{\AA})/F_\mathrm{tot}(6731\mathrm{\AA})$ in that region from Fig.~\ref{sii ratio map}. $^{(b)}$ Surface density of the total kinetic energy of ionised gas in that region. For the North region, we assume the same electron density as for the South region.}     
\end{table}

\subsection{Radio morphology and jet deflection}
\label{jet deflection}
The radio structure of 4C+03.24 has previously been studied by \citet{vanOjik1996AHalo.} using VLA L-, C-, and X-band data. In this paper we present new, deeper Ku-band VLA observations that provide higher angular resolution ($\sim$\,0.15\arcsec) and lower RMS noise than the previous images. The 15\,GHz radio continuum map and the $8.4-15$\,GHz spectral index map are shown in Fig.~\ref{radio map}. We observe one hotspot in the north (N1) and three hotspots in the south (S1, S2 and S3). While the majority of the structure observed here is consistent with that previously reported by \citet{vanOjik1996AHalo.}, we do detect two new features. At the quasar location (marked by a star in the figure), we are able to resolve the jets on either side of the quasar with the higher angular resolution, labelled as `inner jets' in Fig.~\ref{radio map}. The south-western jet is significantly brighter than the north-eastern jet, suggesting that its emission is Doppler-boosted because it points towards our line of sight, whereas the north-eastern jet points away from it. We estimate a jet-to-counter-jet flux ratio of 2.18, which gives an inclination angle of 82.5$\degree$ for a typical jet speed of $\beta=0.995$ \citep{Worrall2004}. Therefore, the inner jets are mostly aligned in the plane of the sky, with a small inclination towards our line of sight. \par

\begin{figure}
\includegraphics[width=\columnwidth]{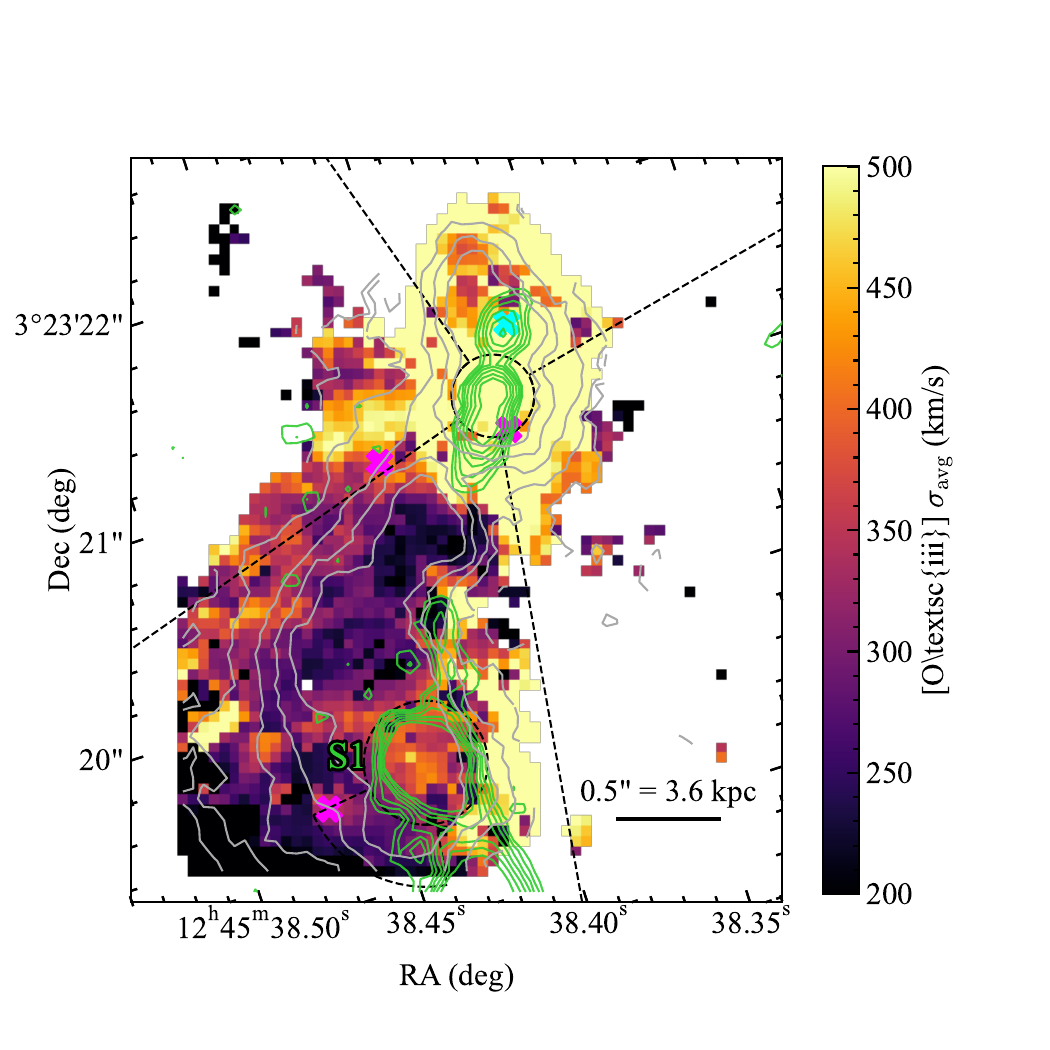}    
\caption{The flux-weighted average velocity dispersion ($\sigma_\mathrm{avg}$) map of the \OIII line, as described in Section~\ref{emission line modelling}. Green contours show the radio emission, and grey contours show the \OIII flux distribution. The hotspot at the deflection region (S1) is marked. Magenta and cyan crosses show the [C\textsc{ii}] and \OIII companions respectively, from \citet{Wang2025}. The black dashed lines show the regions used in the paper.}
\label{avg sigma map}
\end{figure}

A clear deflection of the large-scale jet flow is visible at S1, the brightest, southern hotspot, where the jet position angle changes by \simi$35\degree$. At this location, we also observe slightly larger values in the $\sigma_\mathrm{avg}$ map ($\approx$\,$400$\kms) of the \OIII line shown in Fig.~\ref{avg sigma map}, suggesting jet--gas interaction in this region. Another interesting feature is the extended emission from this hotspot towards the north-west, aligned with the position angle of the inner jets (marked in Fig.~\ref{radio map}). This feature, although low in surface brightness, provides evidence that the bright hotspot at the deflection point (S1) and the hotspots further south are indeed related to the inner jets in 4C+03.24. The spectral index map constructed in Section~\ref{spectral index maps} is shown in Fig.~\ref{radio map}. The spectral index between 8.4 and 15\,GHz spans a large range. At the quasar's location, we find $-0.1\lesssim\alpha_\mathrm{radio}\lesssim0.5$, which is partly attributable to the differing sensitivities and angular resolutions of the two radio images. At the hotspot where the jet deflects, we find a significantly flatter spectrum ($\alpha_\mathrm{radio}\approx-1$) than in the rest of the source, especially at the termination points of the lobes, where the spectrum steepens to $\alpha_\mathrm{radio}\approx-2.0$ to $-2.3$. \par

\section{Discussion}
\label{discussion}

\subsection{Ionising mechanisms in the gas}
\label{ionising mechanism discussion}

The line ratios in Section~\ref{results} show that both quasar photoionisation and shocks are present in the gas in 4C+03.24. Quasar photoionisation dominates at the galaxy position and extends to \simi15\,kpc in the south and \simi5\,kpc in the north, forming an almost biconical structure. Shocks dominate off-axis, in the East and West regions outside the ionisation cone and away from the inner radio jets, out to \simi10\,kpc from the quasar (Fig.~\ref{line class map}). We propose that large-scale outflows, driven by the quasar or the jets, shock the extended gas around the host galaxy. Together, the shocked regions subtend a wider angle around the quasar than the ionisation cone or the jets. This form of mechanical feedback in the source reaches out to \simi10\,kpc, approaching circumgalactic scales. Shock-ionised gas is also detected in and just beyond the jet-deflection region; we propose that it arises from strong jet--gas interaction there (Section~\ref{jet deflection discussion}).\par

Our analysis also reveals that the large spread in the line ratios observed in this system is likely due to mixing between different ionisation mechanisms. In the East, mixing between shock and shock+precursor emission likely explains why the gas here lies between the two model grids in Fig.~\ref{bpt_3d}, whereas the gas in the West overlaps well with shock models. The enhanced precursor contribution in the East would also explain the higher \oiiihbeta~and \oiiioii~values here compared to the West. The reason we observe precursor emission in the East could be due to more gas there ahead of the shock to absorb its ionising radiation, which is supported by the overlapping extended [C\textsc{ii}] emission \citep{Wang2025}, suggesting a larger gas reservoir (Fig.~\ref{line class map}). Alternatively, dust in the pre-shock gas in the West region may shield the gas from shock-front UV photons before they can ionise the gas, suppressing the precursor emission. This level of shielding can be achieved with moderate extinction values; for example, \citet{Vayner2023FirstHost} estimate that $A_V\approx1$--$3$\,mag corresponds to a UV optical depth of $\sim6-20$ assuming the \citet{Calzetti2000} law, which is sufficient to significantly attenuate the ionising radiation. We also find evidence of mixing between shocks and quasar photoionisation in the South region, along the boundary with the East region. This gas sits at the edge of the ionisation cone (Fig.~\ref{line class map}), which would explain why it is not entirely dominated by the quasar's radiation.\par 

In terms of mass and energetics in 4C+03.24, shock-associated gas accounts for $\approx$30\% of the total mass and energy of the ionised gas in the system. This shows that shocks can contribute significantly to the mass and energy budgets of HzRGs, and are therefore crucial to study at this epoch. Our study adds 4C+03.24 to a growing sample of obscured quasars at $z\gtrsim3$ observed with JWST in which shocks are detected on extended spatial scales. These systems, with typical bolometric luminosities of $\approx$\,$10^{47}-10^{48}$\ergpers, exhibit shock-ionised gas out to radial distances of \simi$10$\,kpc and emission-line widths of FWHM \simi$500-1000$\kms \citep{Wang2024JWSTAGN,Vayner2023FirstHost,Vayner2024First3,Saxena2024WidespreadJWST}. For example, in a powerful quasar at $z\sim4.6$, \citet{Vayner2025PowerfulUniverse} find evidence for shock ionisation and kinematically disturbed gas out to radial distances of \simi10\,kpc, indicating mechanical heating of the circumgalactic medium. Similar evidence for shock-ionised gas has also been found in the HzRGs 4C+19.71 ($z\sim3.5$; \citealt{Wang2024JWSTAGN}) and TN\,J1338$-$1942 ($z\sim4.1$; \citealt{Saxena2024WidespreadJWST}). This shows that obscured quasars are ideal for studying the mechanical feedback of AGN on large-scales through shocks, since the circumnuclear dust shields extended gas from quasar photoionisation. In the low-redshift Universe ($z\lesssim0.5$), shocks have likewise been detected in both Seyfert galaxies and quasars using emission-line ratio diagnostics \citep{McElroy2015IFUWinds,DAgostino2019Separating1068,Sankar2025JWST0.4}.\par

\subsection{Comparison to shock model predictions}
\label{shock model discussion}
As shocks travel through the extended medium, they compress the gas, increasing the density in the post-shock cooling region. Constraints obtained for the shock models in the sections above can be used to predict the post-shock densities and compare them with the observed density \citep{Rupke2023TheWind}. Assuming that magnetic pressure in the cooling zone balances the ram pressure of the shock, the maximum compression factor through the shock can be estimated following \citet{Dopita1995SpectralDiagrams,Dopita1996SpectralGrid} as 
\begin{ceqn}
\begin{align}
    \frac{n_\mathrm{H, post}}{n_\mathrm{H, pre}} = \frac{(8\pi\mu m_\mathrm{H})^{1/2} \,v_\mathrm{s}}{B/n^{1/2}},
\end{align}
\end{ceqn}

\noindent where $n_\mathrm{H, post}$ is the post-shock density, $v_\mathrm{s}$ is the velocity of the shock, $B$ is the transverse magnetic field, $\mu$ is the mean molecular weight, and $m_\mathrm{H}$ is the mass of a hydrogen atom. In the East and West regions, shock models with $B=10$\,\microgauss\ and $n_\mathrm{H,pre}=10$\,\cmcube\ best reproduce the line ratios (Section~\ref{line ratio velocity}). Using the luminosity-weighted mean \halpha\ velocity dispersion, $\approx$\,540 \kms in both regions, as the shock velocity\footnote{We note that the models from \citet{Dopita1995SpectralDiagrams} cover the range of shock velocities $150\leq v_{\rm s}\leq500$\,\kms, and we slightly extrapolate the relation here.}, these models predict a maximum post-shock density of $n_\mathrm{H,post}=1310$\,\cmcube . The observed electron densities, 898\,\cmcube\ in the East and 635\,\cmcube\ in the West, lie below this maximum, consistent with emission from post-shock cooling gas.\par

The models also make predictions for the radiative flux from the shock and precursor. Using the relations from \citet{Dopita1995SpectralDiagrams}, and assuming \halpha/\hbeta~$ = 2.86$, the expected \halpha\ luminosity per unit shock surface area for the shock and precursor can be written as 

\begin{ceqn}
\begin{equation}
\begin{aligned}
F_{\rm H\alpha,shock} &= 2.13\times10^{-5}\,v_{\mathrm{s,100}}^{2.41}\,n_{\mathrm{H,pre}} ~~ \text{erg\,s$^{-1}$\,cm$^{-2}$},\\
F_{\rm H\alpha,precursor} &= 2.82\times10^{-5}\,v_{\mathrm{s,100}}^{2.28}\,n_{\mathrm{H,pre}} ~~ \text{erg\,s$^{-1}$\,cm$^{-2}$},
\end{aligned}
\end{equation}
\end{ceqn}

\noindent where $v_{\mathrm{s,100}}$ is the shock velocity in units of 100\kms. For the adopted shock velocity and pre-shock density above, the shock models predict an \halpha~radiative flux of $F_{\rm H\alpha,shock}=1.24\times10^{-2}\,\rm erg\,s^{-1}\,cm^{-2}$ for the shock and $F_{\rm H\alpha,precursor}=1.32\times10^{-2}\,\rm erg\,s^{-1}\,cm^{-2}$ for the precursor. Since the true shock surface area is unknown, we parametrise it relative to the projected area, $A_{\rm shock}=f\,A_{\rm proj}$, where $A_{\rm proj}=3.97\times10^{44}\,\rm cm^{2}$ for the East region and $3.70\times10^{44}\,\rm cm^{2}$ for the West region. The extinction-corrected \halpha~luminosities are $L_{\rm H\alpha,obs}=2.70\times10^{43}\,\rm erg\,s^{-1}$ (East) and $1.65\times10^{43}\,\rm erg\,s^{-1}$ (West). In the East region, where we observe both shock and precursor emission, we solve 
\begin{ceqn}
\begin{equation}
\begin{aligned}
L_{\rm H\alpha,obs} = f\,A_{\rm proj}\left(F_{\rm H\alpha,shock}+F_{\rm H\alpha,precursor}\right)
\end{aligned}
\end{equation}
\end{ceqn}
for $f$, which gives $f=2.7$. In the West region, which is dominated by pure shock emission, $L_{\rm H\alpha,obs}=f\,A_{\rm proj}\,F_{\rm H\alpha,shock}$ gives $f=3.6$. This value would fall to $f=1.7$ if precursor emission were also included for the West region. Reproducing the observed \halpha~luminosities therefore requires a total shock surface area $\sim2.7$--$3.6$ times the projected area. Such values could arise from a clumpy, inclined shock front or from multiple shock surfaces along the line of sight. A higher assumed pre-shock density would lower the required shock surface area, and $f=1$ (i.e.\ $A_{\rm shock}=A_{\rm proj}$) is reached for $n_{\rm pre}=27\,\rm cm^{-3}$ in the East and $36\,\rm cm^{-3}$ in the West, a factor of $\sim2.7$--$3.6$ above the adopted value.\par

Finally, to understand the energy source powering the large-scale shocks in 4C+03.24, we estimate the total energy radiated by the shocks and compare it to the quasar's bolometric luminosity and jet power. We estimate the total shock luminosity using the method described in \citet{Rupke2023TheWind}, and the relations from \citet{Dopita1995SpectralDiagrams}. The total shock luminosity ($L_{\mathrm{T}}$) can be related to the \halpha~luminosity as 

\begin{ceqn}
\begin{align}
    \frac{L_{\mathrm{T}}}{L_{\mathrm{H}\alpha}} = 
    \frac{F_{\rm T}}{F_{\rm H\alpha,shock}+F_{\rm H\alpha,precursor}},
\end{align}
\end{ceqn}
where $F_{\rm T}=2.28\times10^{-3}\,v_{\mathrm{s,100}}^{3.0}\,n_{\mathrm{H,pre}} ~~ \text{erg\,s$^{-1}$\,cm$^{-2}$}$ is the total shock luminosity per unit shock surface area. Using both the shock and precursor contributions for the East region and only the shock contribution for the West region, and the same shock velocity as above gives $L_{\mathrm{T}} \approx 140\,L_{\mathrm{H}\alpha}$ for the East and $L_{\mathrm{T}} \approx 290\,L_{\mathrm{H}\alpha}$ for the West region. Adopting the observed total \halpha~luminosities of the regions gives a total shock luminosity of $8.6\times10^{45}$\ergpers. This is significantly larger than the outflow kinetic power in 4C+03.24 determined by \citet{DallAgnoldeOliveira2026The+03.24} ($\approx$\,$10^{43}$\,\ergpers), suggesting that the mechanical energy of the warm ionised gas outflows cannot alone power the radiated shock luminosity, and that contributions from other phases (cold molecular, hot) are important. We now compare $L_{\mathrm{T}}$ with the quasar bolometric luminosity and jet power. For the jet power, we use the correlation from \citet{Cavagnolo2010} between the radio power and jet power (scatter of $\approx0.7$\,dex). Using the total 15\,GHz flux density and a median spectral index of $\alpha_\mathrm{radio}=-1.4$ for the entire source, we estimate a jet power of $L_{\mathrm{jet}}=8.9\times10^{47}$\,\ergpers. The bolometric luminosity of the quasar in 4C+03.24 is $L_{\mathrm{bol}}=(4.0\pm1.0)\times10^{47}$\,\ergpers \citep{Falkendal2019MassiveGalaxies}. The shock luminosity is therefore \simi$1.0\%$ of $L_{\mathrm{jet}}$ and \simi$2.1\%$ of $L_{\mathrm{bol}}$. Energetically, either the jets or the quasar could power the large-scale shocks we observe in 4C+03.24.

\subsection{What is deflecting the jet?}
\label{jet deflection discussion}

The most striking feature in the radio continuum map of 4C+03.24 is the strong deflection of the jet in the south, at S1 in Fig.~\ref{radio map}. Relative to the inner jets, the change in the position angle of the southern lobe at S1 is \simi$35\degree$. This sharp jet deflection suggests interaction between the jet and gas clouds in the circumgalactic region. The impact of such an interaction would be visible in the ambient gas kinematics. In the Deflection region, we find larger $\sigma_\mathrm{avg}$ values of the \OIII line (Fig.~\ref{avg sigma map}) and a kinetic-energy surface density $\approx$\,2 times higher than in the South region (Table~\ref{region_info_table}), supporting the jet--gas interaction scenario. Such an interaction would likely lead to strong particle reacceleration in the radio plasma. The flattening of the radio spectra at the deflection region S1  ($\alpha_\mathrm{radio}\approx-1$) compared to S2 and S3 ($\approx-1.5$ and $-2$) provides evidence for reacceleration of older particles at the deflection point. This flattening was also observed at lower frequencies ($4.8-8.4$\,GHz) by \citet{vanOjik1996AHalo.}, with similar spectral indices\footnote{\citet{vanOjik1996AHalo.} also report \lyalpha~emission blueshifted by 1100\kms at the deflection region, however, a reanalysis of their NTT slit spectra by \citet{Humphrey2007GiantInfall} showed that this blueshifted \lyalpha~emission lies to the north-west of the nucleus.}.\par

The sudden change in the jet flow direction and the hotspot formation further downstream from S1 have been explained by \citet{vanOjik1996AHalo.} using the jet--gas interaction model of \citet{Lonsdale1986DoubleSources.}. In this model, the jet hits a dense gas cloud (in the Deflection region in Fig.~\ref{4c03_rgb_regions}), burrowing into it and inflating a hot plasma bubble, creating the primary hotspot (S1 in Fig.~\ref{radio map}). This plasma bubble, surrounded by a cloud with an asymmetric distribution, then breaks out from a weak spot in the cloud wall, forming a de Laval nozzle. The plasma exiting the nozzle would be supersonic and collimated, and would create the secondary hotspots observed in the south (S2 and S3 in Fig.~\ref{radio map}). However, this model does not explain the large separation of $1.5\arcsec\approx11$\,kpc between S2 and S3. \citet{vanOjik1996AHalo.} also propose that the massive deflecting cloud does not have to be a single cloud, but could be a region of small but high-density clouds, with low-density gas in between. The clouds hit by the jet could then condense into a `mist' that forms the interaction surface with the jet. In this model, the gas overdensity region would need to be much larger than the jet's working surface area. \par

This scenario would require a gas overdensity in the Deflection region. Figure~\ref{sii ratio map} shows the \siiratio\ ratio map of 4C+03.24, where lower values indicate higher electron densities and higher values indicate lower electron densities. At the deflection point, where the extension to the north-west is also visible, the map suggests an overdense region of $\approx0.27\arcsec$ (2\,kpc) in size. Its median ratio is $R=0.56$ (25th--75th percentile range: 0.50--0.62), which corresponds to an electron density of $4285$\cmcube\ (25th--75th percentile range: 2761--8695\cmcube). The median electron density of the surrounding region is lower, at $355$\cmcube\ (25th--75th percentile range: 40--829\cmcube). This overdensity could therefore be responsible for the jet deflection. Such a density distribution would be consistent with the asymmetric distribution of deflecting clouds expected in the \citet{Lonsdale1986DoubleSources.} model. It might also explain why the plasma outflow is directed to the south of the overdense region, where the gas density appears to be lower.

The \citet{Lonsdale1986DoubleSources.} model is expected to remain stable for the time needed to build up the secondary hotspots, provided the deflecting cloud is massive and dense enough not to be pushed beyond them. Assuming ram-pressure balance between the hotspot and the deflecting cloud, and an upper limit on the hotspot advance speed such that the jet's working surface does not travel beyond the secondary hotspot, \citet{vanOjik1996AHalo.} estimate a minimum cloud density of 0.1\cmcube. For a cloud size of 4\,kpc, they also estimate a mass of $\sim10^{8}$\Msun. The hotspot is unresolved in the $\sim0.15\arcsec$ radio map, which limits its size to $\lesssim1$\,kpc. The working surface of the jet is therefore likely smaller than the overdensity seen in Fig.~\ref{sii ratio map}. Adopting the minimum density of \citet{vanOjik1996AHalo.} for the size of our overdensity, we estimate that a mass of $\gtrsim1.4\times10^{7}$\Msun\ would be needed to deflect the jet. The warm ionised gas mass in this $\sim2$\,kpc region, calculated from the integrated \halpha\ flux and the median electron density, is $\sim2.6\times10^{6}$\Msun, or $\lesssim20\%$ of this value. Because the required mass is a minimum, this fraction is an upper limit and could be significantly lower. The remaining mass could reside in neutral gas cores within the dense clouds, as also suggested by \citet{vanOjik1996AHalo.}.\par

The strong jet--gas interaction could also drive shocks in this region. Most points in the Deflection region agree with quasar photoionisation, but some points in the disturbed gas group (Fig.~\ref{bpt_dist}) have elevated \niihalpha\ ratios, which may indicate mixing between shocks and photoionisation (Section~\ref{3d diagrams}). The scarcity of points with shock-like ratios in the Deflection region could be due to shocked emission being superposed on brighter photoionised emission, since this region lies within the quasar's ionisation cone (Section~\ref{line ratio diagrams}). In the Post-deflection region, we find more points consistent with shock ionisation (Fig.~\ref{ratio_vel}), which we discuss in the next section. Shocks may be easier to detect there because the dense clouds to the north could partly shield the region from the quasar's ionising radiation.\par

The combination of the radio jet deflection, the enhanced $\sigma_\mathrm{avg}$ and kinetic-energy surface density, the flatter radio spectral index, and the \SII-based density enhancement in the Deflection region suggests a jet--gas interaction scenario, which could also explain the multiple hotspots. However, other mechanisms, usually involving jet movement or precession, have also been proposed to explain multiple hotspots in radio-AGN (e.g. \citealt{Horton2023NewJets,Horton2025ComplexDR2,Pentericci2000VLAGalaxies,Snios2020TheJet}). \citet{Horton2023NewJets} identify five such mechanisms in jet simulations. The hotspots in 4C+03.24 resemble their `hotspot splitting' and `stream splitting' models (their Figs.~2 and 5), but there are significant differences.\par

In the hotspot-splitting model, a large terminal hotspot breaks into an active and a passive hotspot as the jet precesses. The passive hotspots, remnants of the original hotspot, are pushed along the contact discontinuity between the lobe and the external medium, back towards the core. The central regions of passive hotspots are expected to shrink, and the hotspots themselves to grow fainter, as they are no longer fed by the jet. If S2 and S3 were passive hotspots that stopped being fed at different times, we would expect significant differences between them in size and brightness, and the large S2--S3 separation ($\approx11$\,kpc) would imply a large precession angle. Instead, S2 and S3 have similar sizes and flux densities in the 15\,GHz map (\simi1.05 and \simi0.97\,mJy, respectively; Fig.~\ref{radio map}) and similar internal energies \citep{vanOjik1996AHalo.}. At 4.8 and 8.4\,GHz, S3 is only slightly brighter than S2 \citep{vanOjik1996AHalo.}. In terms of timescales, we estimate a spectral age of $\approx10^{4}$\,yr for S3 (assuming an equipartition magnetic field and an observed-frame break frequency of 4.8\,GHz), which does not leave sufficient time for S1 to form and separate from S3 by \simi15\,kpc. For slowly precessing jets ($1$--$5$ times per $10^{7}$--$10^{8}$\,yr), \citet{Horton2023NewJets} find that $\approx6.5\times10^{6}$\,yr is needed for such a separation. For rapidly precessing jets (a few tens of times in $10^{7}$\,yr), \citet{vanOjik1996AHalo.} find that the time spent by jet at a given location would be insufficient to build the observed hotspots. We therefore consider hotspot splitting unlikely.

In the stream-splitting model, dense material, possibly entrained from the lobe boundary, splits the jet into two or more streams, each forming a hotspot. Unlike in hotspot splitting, the resulting hotspots would be expected to have similar levels of particle acceleration, whereas S1, S2 and S3 have distinct spectral indices (Fig.~\ref{radio map}). Although spectral indices also depend on the magnetic-field strength and on radiative and adiabatic losses, it is not obvious why hotspots fed by streams from the same splitting event would differ strongly in these properties. In addition, we would not expect to observe such a large separation (up to \simi$15$\,kpc) between the hotspots, because the two flows after splitting remain stable for only a short time. Stream splitting is therefore also unlikely to explain the full radio morphology of 4C+03.24.

\subsection{The Post-deflection region}
\label{post deflection discussion}

The Post-deflection region comprises the gas that lies immediately beyond the Deflection region (Fig.~\ref{4c03_rgb_regions}). It has elevated \oihalpha\ and \siihalpha\ ratios, which are typical of shock-ionised gas, but also \oiiihbeta\ and \oiiioii\ ratios higher than expected from pure shock models. This could be due to mixing between shocks and quasar photoionisation. The location of the shocked gas suggests that the shocks could result from the jet--gas interaction, propagating outwards from S1 and disturbing the gas as they travel. \par

In the jet-deflection model discussed above, the southernmost hotspot S3 is formed by the plasma released from S1. By comparing the total internal energy of S3 with the luminosity of S1, \citet{vanOjik1996AHalo.} find that the hotspot formation timescale of S3 is \simi$10^{5}-10^{6}$\,yr, which we take as the approximate duration of the jet--gas interaction driving the shocks. If we adopt the maximum observed $\sigma=500$\kms\ in this region (Fig.~\ref{v50vssigma}) as the shock velocity, a shock would need \simi\,$4\times10^{6}$\,yr to cross the 2.2\,kpc radial extent of the region, which is longer than this interaction timescale. The shocks may therefore not have had time to traverse and ionise the entire region, consistent with the mixing scenario above, in which not all of the gas in the Post-deflection region is shock-ionised.\par

The kinetic energy in the disturbed gas in the Deflection and Post-deflection region is $(4.0\pm0.9)\times10^{56}$\,erg, which is only \simi5\% of the total kinetic energy in the disturbed gas in this system. Hence, despite the stark morphological signatures of strong jet--gas interaction, only a small fraction of the total kinetic energy in the disturbed gas can be attributed to it. Even if only 1\% of the jet power were transferred to the disturbed ionised gas, it would take only $\approx10^{3}$\,yr for the jets to disturb the gas in the Deflection and Post-deflection regions, which is much shorter than the hotspot build-up time mentioned above. Therefore, a very small fraction of the jet energy would be sufficient to disturb the ionised gas in these regions. \par

\section{Conclusions}
\label{Conclusions}
4C+03.24 is a rare system in the high-redshift Universe in which quasar photoionisation, shocks, precursor emission and jet--gas interaction are all observed simultaneously within a single galaxy. It therefore offers a unique view of the different manifestations of AGN feedback. Our main findings are as follows:

\begin{itemize}
    \item The emission-line ratio maps reveal a biconical structure with enhanced \oiiihbeta~and \oiiioii~ratios and lower \niihalpha, \oihalpha~and \siihalpha~ratios. We identify it as the quasar ionisation cone (Central, North and South regions).

    \item Off-axis from the cone, in the East and West regions, we find evidence for shocks extending to radial distances of \simi10\,kpc. The elevated \oihalpha, \niihalpha~and \siihalpha~ratios and the large velocity dispersions are consistent with shock models in multiple line-ratio diagnostic diagrams.

    \item The line-ratio vs velocity analysis indicates mixing between shock and shock+precursor emission in the East region. It also indicates mixing between shocks and quasar photoionisation near the edges of the cone in the South region, and in the Deflection and Post-deflection regions.

    \item We estimate that $\approx$\,30\% of the ionised gas mass and kinetic energy is associated with shocks. Shocks can therefore contribute substantially to the mass and energy budgets of ionised gas in obscured quasars.

    \item The radio morphology is complex, with a strongly deflected jet in the southern region. The relatively flat radio spectral index there ($\alpha_\mathrm{radio}\approx-1$), compared to the surroundings, suggests particle reacceleration, consistent with a strong jet--gas interaction.

    \item The jet is likely deflected by a $\sim$2\,kpc overdense structure ($n_{e} \approx 4.3 \times 10^3\,\rm cm^{-3}$). The interaction is evident in the broader emission-line widths and the enhanced kinetic-energy surface densities in the Deflection region. We also find evidence for shocks further downstream in the Post-deflection region, although the emission there is partly diluted by mixing with the ionisation cone.
\end{itemize}

Together, these results show how AGN-driven feedback, acting through multiple channels (quasar radiation, the radio jets and shocks), affects the warm ionised gas in 4C+03.24. Such systems, where several feedback channels can be separated within one galaxy, are valuable for understanding AGN feedback beyond cosmic noon.

\begin{acknowledgements}
We would like to thank Maya Horton for insightful discussions on the multiple-hotspot models, and the anonymous referees for their comments. This study was financed in part by the Coordenação de Aperfeiçoamento de Pessoal de Nível Superior (CAPES-Brasil, 88887.985730/2024-00). This work is based in part on observations made with the NASA/ESA/CSA James Webb Space Telescope. The data were obtained from the Mikulski Archive for Space Telescopes at the Space Telescope Science Institute (STScI), which is operated by the Association of Universities for Research in Astronomy (AURA), Inc., under NASA contract NAS 5-03127 for JWST. These observations are associated with program \#GO-01970. Support for program \#GO-01970 was provided by NASA through a grant from STScI.
\end{acknowledgements}
\bibliographystyle{aa} 
\bibliography{References}

\begin{appendix}
\onecolumn
\section{Additional figures}

\begin{figure}[H]
\centering
\includegraphics[width=0.95\textwidth]{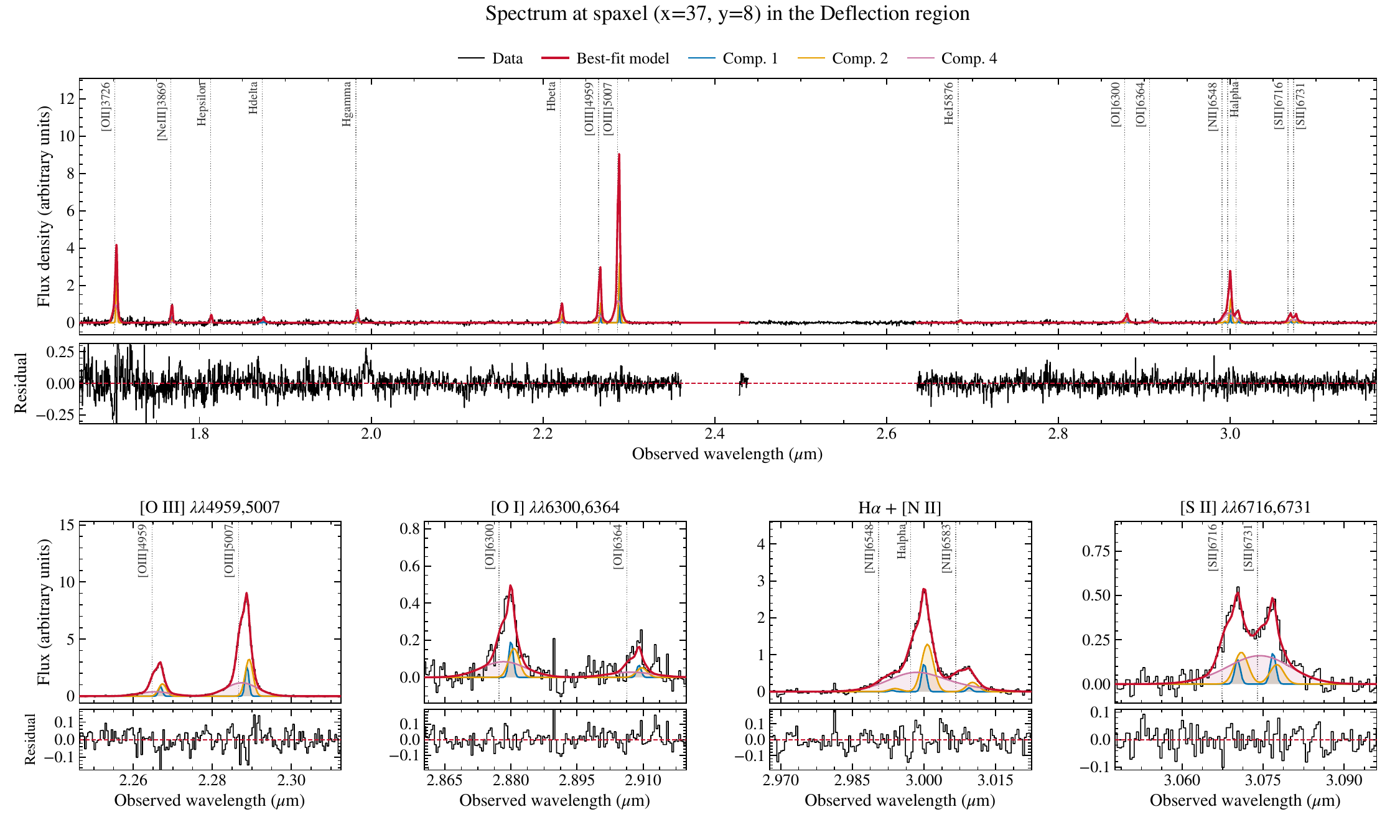}\vspace{0.4cm}
\includegraphics[width=0.95\textwidth]{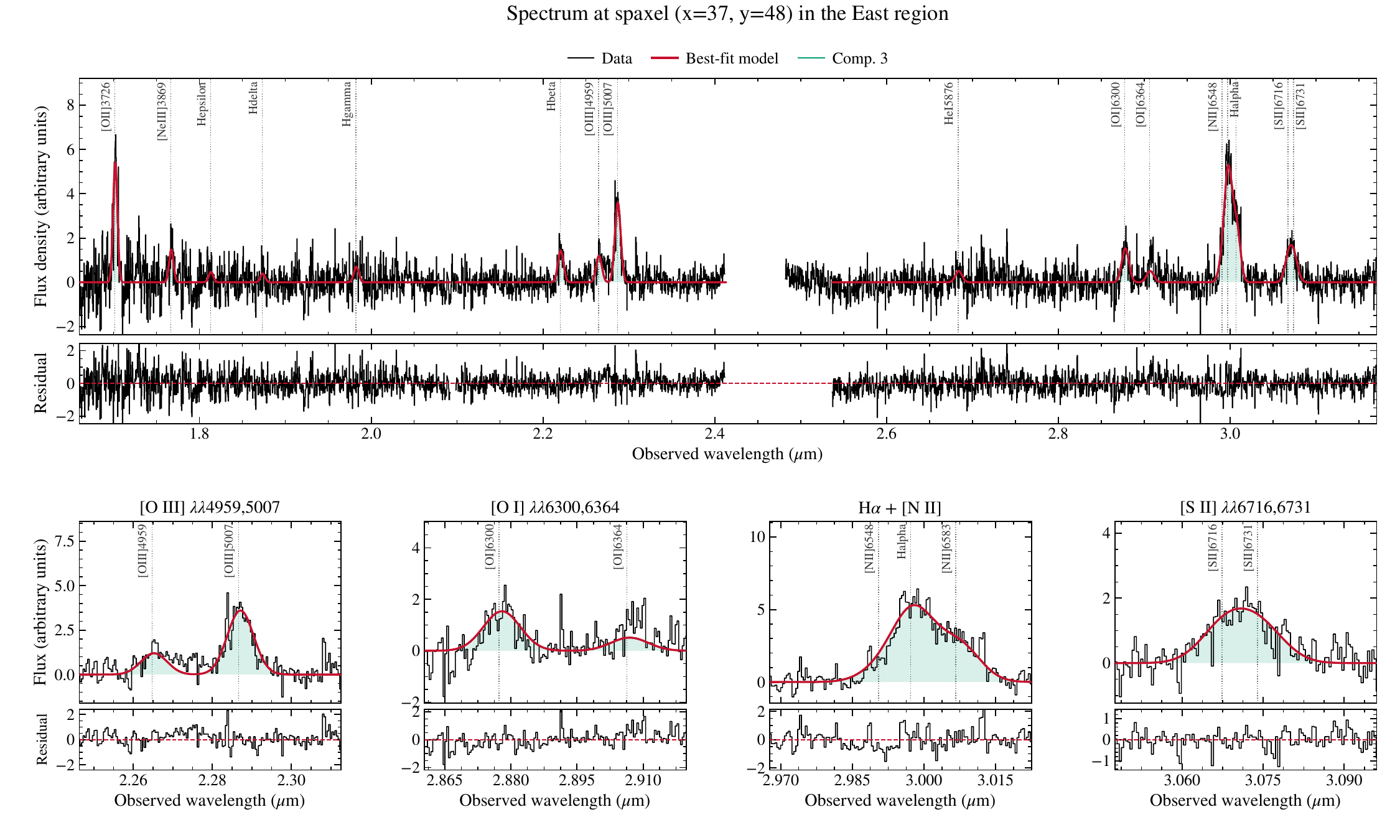}
\caption{Examples of a high-SNR (top) and a low-SNR (bottom) spectrum, with the best-fit models and zoom-ins on some of the emission lines used in this work (Sect.~\ref{emission line modelling}). The top panel shows a spaxel in the Deflection region, where the three \Oi~components have $\rm SNR=3.8$, 3.1 and 1.7. The bottom panel shows a spaxel in the East region, where the single \Oi~component has $\rm SNR=2.6$.}
\label{spaxel_fit}
\end{figure}

\begin{figure}
\centering
\includegraphics[width=0.9\textwidth]{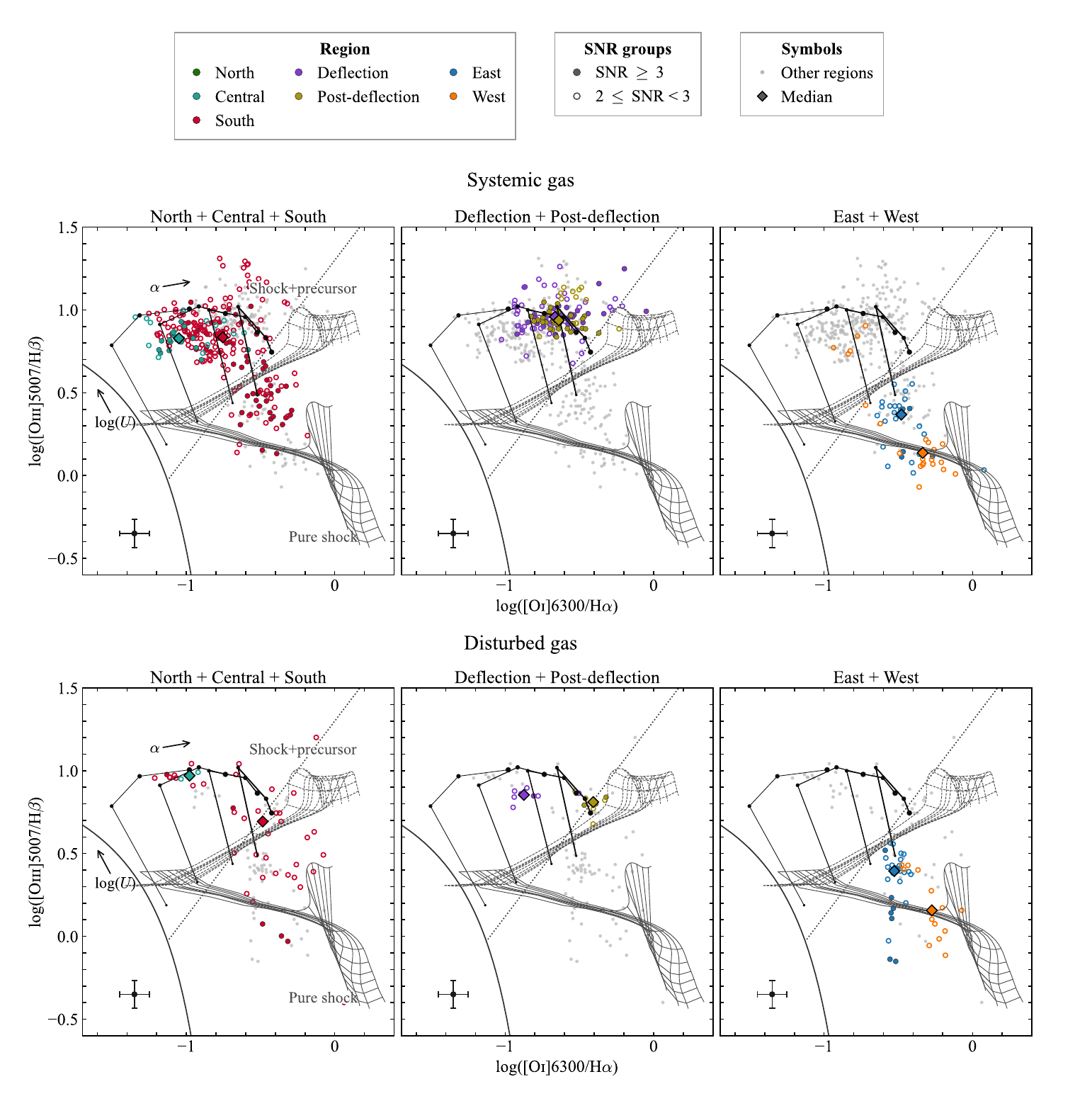}\\
\includegraphics[width=0.95\textwidth]{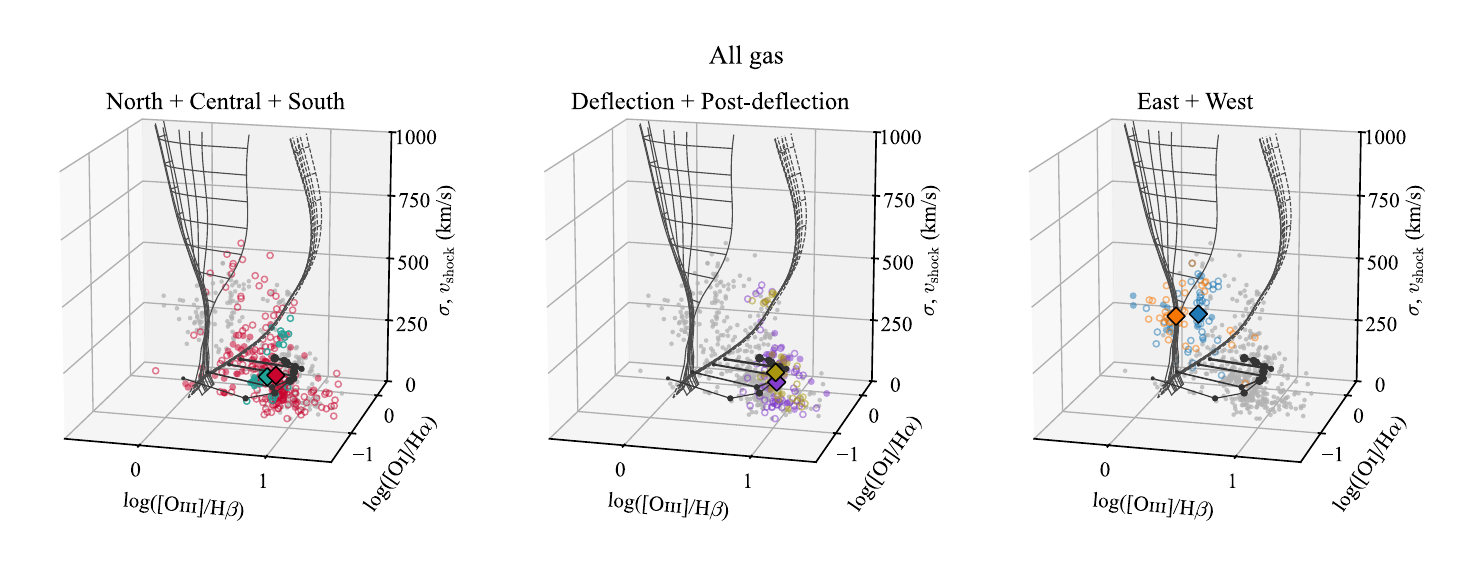}\\
\caption{\oiiihbeta~versus \oihalpha~diagnostic diagrams for the systemic (top panel) and disturbed (middle panel) components, and the corresponding 3D diagnostic diagram (bottom panel). Symbols and model grids are as in Figs.~\ref{bpt_quiesc}, \ref{bpt_dist} and \ref{bpt_3d}.}
\label{bpt_appendix}
\end{figure}

\end{appendix}
\end{document}